\documentclass[letterpaper,twocolumn,10pt,dvipsnames]{article}

\usepackage{usenix2019_v3}
\usepackage{enumitem}
\usepackage[numbers,square,sort&compress]{natbib}

\usepackage{subcaption}
\usepackage{newtxtt}
\usepackage{glossaries}
\usepackage{xr}
\usepackage{xspace}
\usepackage[all]{hypcap}
\usepackage{cleveref}

\makeatletter
\AddToHook{cmd/appendix/before}{%
    \def\cref@section@alias{appendix}%
}
\makeatother

\usepackage{eso-pic}
\usepackage{comment}

\usepackage{minted}
\setminted{linenos,fontsize=\footnotesize,escapeinside=~~}
\usepackage{tikz}
\usetikzlibrary{tikzmark}

\usepackage{booktabs}
\usepackage{multirow}
\usepackage{threeparttable}

\usepackage{todonotes}

\newcommand\sysname{\textsc{Lauberhorn}\xspace}
\newcommand\syslow{lauberhorn}
\newcommand\sys{LH\xspace}
\newcommand\tftf{LCT\xspace} 

\newcommand\lci{\textsc{CleanInvalidate}\xspace}

\newcommand\us{$\mu$s\xspace}

\newcommand*\circled[1]{\tikz[baseline={([yshift=-.34em]char.center)}]{%
  \node[shape=circle,draw,inner sep=0pt,minimum size=1.02em] (char)
    {\ifnum#1>9 \scalebox{.8}[1]{\footnotesize#1}\else#1\fi};}}
\glsdisablehyper

\newacronym{acpi}{ACPI}{Advanced Configuration and Power Interface}
\newacronym{acs}{ACS}{ATA Command Set}
\newacronym{afu}{AFU}{Accelerator Function Unit}
\newacronym{ahci}{AHCI}{Advanced Host Controller Interface}
\newacronym{ascii}{ASCII}{American Standard Code for Information Interchange}
\newacronym{asic}{ASIC}{Application-Specific Integrated Circuit}
\newacronym{ata}{ATA}{AT Attachment}
\newacronym{atapi}{ATAPI}{AT Attachment Packet Interface}
\newacronym{atf}{ATF}{ARM Trusted Firmware}
\newacronym{bar}{BAR}{Base Address Register}
\newacronym{bdk}{BDK}{Board Development Kit}
\newacronym{bist}{BIST}{Built-in Self-test}
\newacronym{bmc}{BMC}{Baseboard Management Controller}
\newacronym{bram}{BRAM}{Block RAM}
\newacronym{caam}{CAAM}{Cryptographic Acceleration and Assurance Module}
\newacronym{cam}{CAM}{Common Access Method}
\newacronym{capi}{CAPI}{Coherent Accelerator Processor Interface}
\newacronym{capp}{CAPP}{Coherent Accelerator Processor Proxy}
\newacronym{cca}{CCA}{Confidential Compute Architecture}
\newacronym{ccip}{CCI-P}{Core Cache Interface}
\newacronym{ccix}{CCIX}{Cache Coherent Interconnect for Accelerators}
\newacronym{ccpi}{CCPI}{Cavium Coherent Processor Interconnect}
\newacronym{ci}{CI}{Continuous Integration}
\newacronym{clut}{CLUT}{Cache Line Under Test}
\newacronym{cpld}{CPLD}{Complex Programmable Logic Device}
\newacronym{cpu}{CPU}{Central Processing Unit}
\newacronym{cxl}{CXL}{Compute eXpress Link}
\newacronym{dac}{DAC}{Digital Analog Converter}
\newacronym{dc}{DC}{Display Controller}
\newacronym{dep}{DEP}{Data Execution Prevention}
\newacronym{dma}{DMA}{Direct Memory Access}
\newacronym{dos}{DoS}{denial-of-service}
\newacronym{dsp}{DSP}{Digital Signal Processor}
\newacronym{dut}{DUT}{Device Under Test}
\newacronym{eci}{ECI}{Enzian Coherence Interface}
\newacronym{edma}{eDMA}{Enhanced Direct Memory Access}
\newacronym{ept}{EPT}{Extended Page Table}
\newacronym{esai}{ESAI}{Enhanced Synchronous Audio Interface}
\newacronym{esp}{ESP}{Executable Space Protection}
\newacronym{fat}{FAT}{File Allocation Table}
\newacronym{fis}{FIS}{Frame Information Structure}
\newacronym{fiu}{FUI}{FPGA Interface Unit}
\newacronym{fmc}{FMC}{FPGA Mezzanine Card}
\newacronym{fpga}{FPGA}{Field-Programmable Gate Array}
\newacronym{fsis}{FSIS}{Filesystem Information Sector}
\newacronym{fsm}{FSM}{Finite State Machine}
\newacronym{gpu}{GPU}{Graphics Processing Unit}
\newacronym{gqr}{GQR}{Generalized-Quasi-Reduction}
\newacronym{gsync}{\textsc{GSync}}{Global Synchronization}
\newacronym{hba}{HBA}{Host Bus Adapter}
\newacronym{hbm}{HBM}{High-Bandwidth Memory}
\newacronym{hpc}{HPC}{High-Performance Computing}
\newacronym{i2c}{I\textsuperscript{2}C}{Inter-Integrated Circuit}
\newacronym{ich}{ICH}{I/O Controller Hub}
\newacronym{ic}{IC}{Integrated Circuit}
\newacronym{idc}{IDC}{Inter-Domain Communication}
\newacronym{idl}{IDL}{Interface Definition Language}
\newacronym{iee}{IEE}{Inline Encryption Engine}
\newacronym{ipc}{IPC}{Inter-Process Communication}
\newacronym{ipi}{IPI}{Inter-Processor Interrupt}
\newacronym{ip}{IP}{intellectual property block}
\newacronym{ipmi}{IPMI}{Intelligent Platform Management Interface}
\newacronym{iut}{IUT}{Implementation Under Test}
\newacronym{kaslr}{KASLR}{Kernel Address Space Layout Randomization}
\newacronym{lba}{LBA}{Logical Block Address}
\newacronym{llc}{LLC}{Last-Level Cache}
\newacronym{lru}{LRU}{Least-recently used}
\newacronym{mmio}{MMIO}{Memory-Mapped I/O}
\newacronym{mmu}{MMU}{Memory Management Unit}
\newacronym{mpsoc}{MPSoC}{Multiprocessor System-on-a-Chip}
\newacronym{mpu}{MPU}{Memory Protection Unit}
\newacronym{mpx}{MPX}{Memory Protection Extensions}
\newacronym{msi}{MSI}{Message-Signaled Interrupt}
\newacronym{mu}{MU}{Messaging Unit}
\newacronym{ndp}{NDP}{Near-Data Processing}
\newacronym{ncq}{NCQ}{Native Command Queueing}
\newacronym{nic}{NIC}{Network Interface Adaptor}
\newacronym{nmp}{NMP}{Near-Memory Processing}
\newacronym{numa}{NUMA}{Non-Uniform Memory Access}
\newacronym{nvme}{NVMe}{NVM Express}
\newacronym{ocapi}{OpenCAPI}{Open Coherent Accelerator Processor Interface}
\newacronym{oci}{OCI}{Octeon III multi-node Interconnect}
\newacronym{os}{OS}{Operating System}
\newacronym{pae}{PAE}{Physical Address Extensions}
\newacronym{pata}{PATA}{Parallel ATA}
\newacronym{pcb}{PCB}{Printed Circuit Board}
\newacronym{pcie}{PCIe}{PCI Express}
\newacronym{pci}{PCI}{Peripheral Component Interconnect}
\newacronym{piix}{PIIX}{PCI IDE ISA Xcelerator}
\newacronym{pim}{PIM}{Processing In Memory}
\newacronym{pio}{PIO}{Programmed I/O}
\newacronym{pmbus}{PMBus}{Power Management Bus}
\newacronym{pmd}{PMD}{Poll Mode Driver}
\newacronym{prd}{PRD}{Physical Region Descriptor}
\newacronym{psci}{PSCI}{Power State Coordination Interface}
\newacronym{psl}{PSL}{POWER Service Layer}
\newacronym[longplural={Page Table Entries}]{pte}{PTE}{Page Table Entry}
\newacronym{qpi}{QPI}{QuickPath Interconnect}
\newacronym{rdma}{RDMA}{Remote Direct Memory Access}
\newacronym{rfis}{RFIS}{Received FIS}
\newacronym{rpc}{RPC}{Remote Procedure Call}
\newacronym{rtc}{RTC}{Real Time Clock}
\newacronym{rtt}{RTT}{round-trip time}
\newacronym{sai}{SAI}{Synchronous Audio Interface}
\newacronym{sata}{SATA}{Serial ATA}
\newacronym{sbc}{SBC}{single board computer}
\newacronym{scsi}{SCSI}{Small Computer System Interface}
\newacronym{scu}{SCU}{System Controller Unit}
\newacronym{sdk}{SDK}{Software Development Kit}
\newacronym{seco}{SECO}{Security Controller}
\newacronym{sgx}{SGX}{Software Guard Extensions}
\newacronym{simd}{SIMD}{Single Input Multiple Data}
\newacronym{sim}{SIM}{SCSI Interface Module}
\newacronym{skb}{SKB}{System Knowledgebase}
\newacronym{smbus}{SMBus}{System Management Bus}
\newacronym{smc}{SMC}{Secure Monitor Call}
\newacronym{smm}{SMM}{System Management Mode}
\newacronym{smmu}{SMMU}{System Memory Management Unit}
\newacronym[longplural={Systems-on-Chip}]{soc}{SoC}{System-on-Chip}
\newacronym[longplural={Systems-on-Module}]{som}{SoM}{System-on-Module}
\newacronym{spl}{SPL}{System Protocol Layer}
\newacronym{tap}{TAP}{Test Access Port}
\newacronym{tcb}{TCB}{Trusted Computing Base}
\newacronym{tcm}{TCM}{Tightly Coupled Memory}
\newacronym{tcp}{TCP}{Transmission Control Protocol}
\newacronym{tdp}{TDP}{Thermal Design Power}
\newacronym{tee}{TEE}{Trusted Execution Environment}
\newacronym{tfa}{TF-A}{Trusted Firmware-A}
\newacronym{tlb}{TLB}{Translation Lookaside Buffer}
\newacronym{tpu}{TPU}{Tensor Processing Unit}
\newacronym{ttbr}{TTBR}{Translation Table Base Register}
\newacronym{uart}{UART}{universal asynchronous receiver-transmitter}
\newacronym{uefi}{UEFI}{Unified Extensible Firmware Interface}
\newacronym{upi}{UPI}{Universal Path Interconnect}
\newacronym{usb}{USB}{Universal Serial BUS}
\newacronym{vfpga}{vFPGA}{Virtual FPGA}
\newacronym{vfs}{VFS}{Virtual Filesystem}
\newacronym{vliw}{VLIW}{Very Long Instruction Word}
\newacronym{vpu}{VPU}{Video Processing Unit}
\newacronym{xmpu}{XMPU}{Xilinx Memory Protection Unit}
\newacronym{xppu}{XPPU}{Xilinx Peripheral Protection Unit}
\newacronym{xrdc}{XRDC}{Extended Resource Domain Controller}
\newacronym{xdr}{XDR}{eXternal Data Representation}
\newacronym{thp}{THP}{Transparent Huge Page}
\newacronym{ddio}{DDIO}{Direct Data I/O}
\newacronym{dbms}{DBMS}{Database Management System}
\newacronym{gc}{GC}{Garbage Collection}
\newacronym{cs}{CS}{critical section}
\newacronym{pc}{PC}{program counter}

\newacronym{amac}{AMAC}{Asynchronous Memory Access Chaining}
\newacronym{dcs}{DCS}{Directory Controller Slice}
\newacronym{mig}{MIG}{Memory Interface Generator}
\newacronym{csr}{CSR}{compressed sparse row}
\newacronym{clfr}{CLFR}{cache line fetch rate}
\newacronym{mvcc}{MVCC}{multiversion concurrency control}

\glsunset{os}
\glsunset{fpga}
\glsunset{pci}
\glsunset{pcie}
\glsunset{usb}
\glsunset{asic}
\glsunset{numa}

\begin{document}

\date{}

\title{\sysname{}: Bypassing kernel bypass for flexible, ultra-low-overhead RPC}

\author{
{\rm Pengcheng Xu, Sven Glinz, Jasmin Schult, Zikai Liu, Timothy Roscoe} \\
ETH Zurich \\
{\rm \{pengcheng.xu,jasmin.schult,zikai.liu,troscoe\}@inf.ethz.ch, sglinz@student.ethz.ch}
}

\maketitle

\begin{abstract}

Remote procedure call (RPC) is the backbone of microservices and serverless
computing. RPC systems suffer numerous CPU overheads, the data center tax,
in addition to executing the desired remote function: CPU-NIC DMA costs,
RPC dispatch, marshalling, and scheduler costs due to the need to
colocate services. These overheads add latency, cost energy, and limit
efficiency in hyperscale data centers, and disproportionately impact small
requests -- the common case at hyperscale. In response, production systems
use kernel-bypass networking and core pinning to avoid context-switch
costs, trading flexibility and co-location for performance. Recent research
tries to restore scheduling flexibility to these systems by dedicating CPU
cores that re-balance core assignments based on queue observations.

We take a radically different approach to low-latency networking with
\sysname{}, a cache-coherent smartNIC deeply integrated with the
OS scheduler. \sysname{} can reduce RPC dispatch to 3 CPU instructions
through \emph{handler trampolines}. Above this low-latency basis, \sysname{}
efficiently co-locates latency-sensitive applications, reassigning worker
cores cooperatively according to OS-loaded NIC-side scheduling policies
without requiring a dedicated CPU scheduling core.

We prototype \sysname{} on a cache-coherent CPU-FPGA research platform.
For small requests, \sysname{} shows half the latency of
kernel-bypass networking yet allows scheduling at request granularity. 
\sysname{} can also reassign cores on demand more than twice as fast
as state-of-the-art systems like Caladan. \sysname{} outperforms
microsecond-level task schedulers both at median and tail for small
requests while maintaining high flexibility, supporting complex RPC and
non-RPC applications with specialized scheduling policies.

\end{abstract}

\section{Introduction}
\label{sec:intro}

\begin{figure}[t]
    \subcaptionbox{Conventional DMA-based \label{fig:intro:overview-dma}}
        {\includegraphics{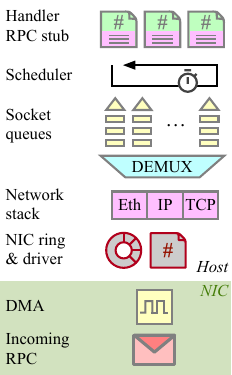}}
        \hfill
    \subcaptionbox{\sysname \label{fig:intro:overview-lh}}
        {\includegraphics{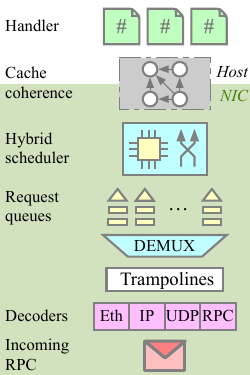}}
    \caption{Receiving and handling an RPC request}
    \label{fig:intro:overview}
\end{figure}

\gls{rpc} is a cornerstone of almost all datacenter networked systems,
including micro-services and serverless computing.  Work characterizing RPC
workloads~\cite{seemakhupt_cloud-scale_2023} shows that short
\gls{rpc} invocations (around 1\us) make up a significant
portion of all \gls{rpc} workloads.

However, traditional datacenter \gls{rpc}
stacks and the hardware underlying (using DMA with PCIe-based NICs)
incur both high latency and CPU overhead, above the cycles spent
executing the actual remote procedure itself. Many of these overheads
are fixed and so disproportionately impact short invocations,
significantly lowering their efficiency.

We argue in \Cref{sec:motivation} that these overheads arise
from fundamental, yet outdated, assumptions both about network
adapters (such as the need to decouple network send/receive from CPU
processing with DMA descriptor queues) and microservice workloads
(such as that servers run an unpredictable mixture of services and
other jobs).

Modern data center architecture, however, no longer conforms
to these assumptions.  Emerging \emph{cache-coherent interconnects} allow low-latency
high-bandwidth communication between CPU and NIC with very low
CPU overhead.  Data center orchestration exerts much more tight
control over service placement, both on servers and individual cores.

Our response is to co-design the NIC and
OS in order to fully exploit cache-coherent interconnects.
\sysname is a low-overhead, cache-coherent offloading smart NIC that
can in some cases remove practically all of the ``data center tax'',
dispatching an \gls{rpc} in as little as 3 machine instructions.
\Cref{fig:intro:overview} shows how \sysname differs from traditional PCIe
DMA-based \gls{rpc} systems.  Hardware-generated \emph{request trampolines}
allow \gls{rpc} dispatch to already-running processes with almost zero software
overhead, while cores can be rapidly reassigned through a \emph{multi-level
scheduling} approach: the OS delegates to the NIC authority over what network
task the CPU executes, allowing a core to be allocated in-line to a different
task with far lower latency than SOTA systems.

Compared against Caladan~\cite{fried_caladan_2020}, \sysname reduces hot-path
CPU time by \textbf{8.2x} for small RPCs and reclaims cores \textbf{2.6x
faster}.  When colocating latency-sensitive applications, \sysname incurs
\textbf{47\% fewer kernel traversals} with comparable tail latency
\emph{without a dedicated scheduling core}.  \sysname supports both existing
applications such as memcached and RPC applications with complicated call
patterns like Raft.

We survey the current state of \gls{rpc} stacks and hardware in
\Cref{sec:motivation} and describe the \sysname model in
\Cref{sec:design}.  Our implementation is presented in
\Cref{sec:impl}, and we evaluate its performance against
previous work in \Cref{sec:eval}.

\section{Background} \label{sec:motivation}

In a traditional PCIe DMA-based system
(\Cref{fig:intro:overview-dma}) an incoming packet is copied into a
descriptor ring (chosen by e.g. RSS~\cite{intel_corporation_improving_2007}), and the NIC raises an
interrupt to bring a core into the
kernel.  The packet is read from DMA buffers and, during protocol
processing, demultiplexed to a socket queue.  The kernel notifies the
scheduler that any process waiting on the socket is runnable, and the
scheduler will eventually dispatch it to handle the request.

\textbf{Kernel bypass} has long been used to remove context switch
overhead from this
process~\cite{belay_ix_2014,peter_arrakis_2016,zhang_demikernel_2021,the_linux_foundation_myth-busting_2020},
mapping DMA queues directly to user space and letting threads spin on
them, aided by the ability of modern NICs to perform sophisticated
flow steering and demultiplexing, and the use of IOMMUs to enable safe
user space DMA.

However, bypass by itself leaves open the problem of scheduling cores
to handle incoming packets, except that now the scheduler is
oblivious to packet arrival, leading to \emph{networking
blackout}~\cite{humphries_ghost_2021}: preemptive schedulers can
reclaim a core from a kernel-bypass application, leaving incoming
network packets stranded until the next scheduling quantum.

Production deployments of kernel-bypass networking thus may pin
applications to dedicated CPU cores to avoid preemption, but reducing
overall utilization and making it hard for an application to scale up
as more load arrives.

This has led to \textbf{dedicating cores to scheduling}
network-facing applications based on information from the NIC,
bypassing the kernel
scheduler~\cite{kaffes_shinjuku_2019}. Snap~\cite{marty_snap_2019}
dedicates cores to protocol processing and request dispatch.
Shenango's \emph{IOKernel}
core~\cite{ousterhout_shenango_2019} dispatches network requests to
polling worker cores and assigns cores based on networking demand;
Caladan~\cite{fried_caladan_2020} extends this, exploiting NIC flow
steering to remove request forwarding overhead.  SBB~\cite{hu_sbb_2026}
decentralizes scheduling onto multiple cores through user-level interrupts.

The increasing ability of high-performance NICs to handle protocol processing
(including RPC marshaling) and related
computation~\cite{eran_nica_2019,zhang_rpcacc_2024,schneider_fpspin_2025,
nvidia_corporation_nvidia_2021,amazon_web_services_security_2026} has led to
\textbf{smartNIC offload:} RingLeader~\cite{lin_ringleader_2023} offload
scheduling to a DMA-based NIC; Wave~\cite{humphries_wave_2025} extends this to
RPC processing and other ghOSt~\cite{humphries_ghost_2021} agents.  These
solutions suffer from weak cores on the NIC, but more crucially expensive PCIe
communication: DMA is optimized for throughput but is only efficient for large
transfers due to descriptor setup overhead and chatty synchronization. Smaller
requests pay a disproportionate latency penalty from these overheads.

\textbf{New interconnects} are also challenging the assumption that
PCIe DMA to DRAM is the most efficient way to handle RPC requests.
Technologies like Intel DDIO~\cite{intel_intel_2012} allow I/O devices
to access the \gls{llc}, although still require DMA control structures
backed by DRAM and can pollute the cache for other
workloads~\cite{yuan_dont_2021};
\gls{cxl}~\cite{cxl_consortium_compute_2022} targets coherently attached devices as well.
Dagger~\cite{lazarev_dagger_2021} explores a
cache-coherent interconnect for the CPU-NIC interface, although
still using descriptor rings. CC-NIC~\cite{schuh_cc-nic_2024} uses a NUMA server to simulate
descriptor management strategies for cache-coherent NICs.
\citet{ruzhanskaia_rethinking_2024} adopt a radically different
approach, exploiting message-level access to a coherent
interconnect~\cite{ramdas_cckit_2025} to directly exchange cache
lines. We base the \sysname data plane on a similar scheme.

A very different line of work to ours has explored \textbf{Near-core
  and on-core \gls{rpc} accelerators} that benefit from low-latency
access to main
memory~\cite{jang_specialized_2020,pourhabibi_optimus_2020,pourhabibi_cerebros_2021,karandikar_hardware_2021,ibanez_nanopu_2021}

\textbf{\sysname} is a flexible and low-latency RPC system with ultra low CPU
overhead on both the hot and cold path.  Its centerpiece, the \sysname Coherent
Transport (\tftf), passes a message between the CPU and NIC
\emph{synchronously} using cache-coherent interconnects.

\tftf unifies three key aspects of network processing with \textbf{a single
instruction}: the NIC \emph{delivering a request} to a core, a core
\emph{indicating readiness} to the scheduler, and marking a safe cooperative
\emph{scheduling point} for core reclaim.  These are separate and often
expensive operations in conventional systems.
Through \tftf, \sysname reunites kernel-bypass networking and scheduling.  It
solves the \emph{networking blackout} problem using a scheduling contract
where the application:
\begin{itemize}[nosep]
    \item \emph{drains runnable work} before calling receive;
    \item will be awoken when work \emph{visible} to the NIC appears.
\end{itemize}
The NIC can reclaim a core safely without stranding any work under this
contract, as no host work is invisible to the scheduler on the NIC.
\section{The \sysname model}\label{sec:design}

We present the \sysname communication model and the design principles
behind it here; details of our specific implementation are in
\Cref{sec:impl}.  We first discuss the data plane fast path, and
then later describe the scheduling infrastructure.

\subsection{Data plane} \label{sec:design:deliver}

\begin{figure}[t]
    \includegraphics[width=\linewidth]{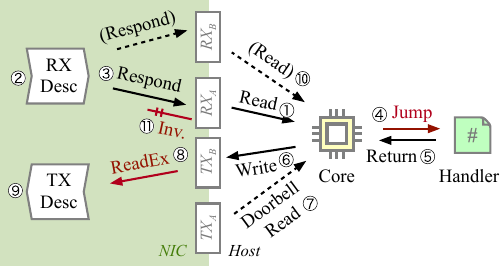}
    \caption{Passing messages between CPU and NIC with \tftf}
    \label{fig:design:tftf}
\end{figure}

The goal of the \sysname data plane is to reduce the CPU overhead of
``fast path'' \glspl{rpc} - those where a core is already running the
requested service -- significantly beyond that possible with existing
solutions.

The foundation of \sysname's fast path is the \sysname Coherent
Transport (\tftf) (\Cref{fig:design:tftf}), inspired by the protocol in
\citet{ruzhanskaia_rethinking_2024}, which repurposes a conventional
MESI-like directory-based cache coherence protocol to exchange
messages between the NIC and both user-space applications and the OS
kernel via double-buffering of cache lines homed on the NIC.

\textbf{Basic operation:} Each active application thread has two \tftf
channels, one for receive $RX$ and one for transmit $TX$.  We first
describe \tftf for small (cache-line sized) messages.

Each channel consists of two cache lines ($RX_A$, $RX_B$ or $TX_A$,
$TX_B$) and both CPU and NIC maintain a \emph{parity bit} which
denotes one of the two lines as currently ``primary''.

To receive a message, a thread updates \emph{parity} for $RX$ and
executes a load from primary line (say, $RX_A$) on the NIC
\circled{1}.

The NIC observes this as a cache fill request and waits until
its internal scheduler directs a message to this channel \circled{2},
whereupon it replies with the line $RX_A$ containing a descriptor
\circled{3} and the load instruction retires.  The user thread now has
$RX_A$ in L1 containing the first words of the request -- indeed, all of it for small requests
-- and calls the request handler \circled{4} to serve the request and
return the result of the RPC call \circled{5}, which it then writes to
the current $TX$ primary line (say, $TX_B$) \circled{6} and issues
a \emph{doorbell read} on the other line (here, $TX_A$) \circled{7},
signaling that the transmit message is fully written.  It then updates
its parity for $TX$, swapping the roles of $TX_A$ and $TX_B$.

The NIC responds to the doorbell read by exclusively fetching
$TX_B$ \circled{8} to fetch the RPC response and send
it out on the network \circled{9}.  It also inverts its $TX$ parity flag.

The request is now handled.  To fetch the next request, the CPU issues
a load on $RX_B$ this time \circled{10} for the next request.  When the NIC
sees this request for the $RX_B$ line, it issues a \lci operation to
$RX_A$ \circled{11} and updates its $RX$ parity flag.  When the next
request comes in, the NIC then serves it in the new cacheline, and the
cycle repeats.

\textbf{Larger requests:} Requests and responses larger than a single
cache line use an additional set of \emph{overflow} lines.  These
carry no particular control semantics, and are invalidated where
necessary by the NIC and CPU.  Typically there should be enough lines
to handle a MTU-sized RPC; larger requests are diverted to the
\sysname legacy path.

\textbf{Avoiding bus timeouts:} When no requests are available, \tftf
blocks a waiting core's load instruction by not replying to the cache
fill request \circled{3}.  This completely eliminates unnecessary bus traffic and energy consumption
due to polling.  When a request arrives, the read returns immediately,
adding no extra latency.  However, a cache fill should not delay
\emph{indefinitely}, since this causes a timeout in the memory
system, triggering an unrecoverable exception.

We avoid this by returning a ``retry'' message in before the bus read times
out.  In real systems, such hardware
timeouts are generous: our implementation always replies within 15 ms,
which is comfortably before a bus error occurs.

A blocking receive \emph{synchronizes} the CPU and NIC \emph{in-band},
allowing the NIC to precisely track if the core is ready
to receive a request with no extra control-path requests.  This enables fast
cooperative descheduling and also provides a scheduling signal for the policy
engine (\Cref{sec:design:sched}).

A more subtle issue is that blocking coherence transactions is also subject to
microarchitectural restrictions on the number of in-flight requests.
These can be satisfied, but entail careful placement of \tftf cache lines; our
implementations honors these and we detail this further in
\Cref{sec:appendix:2f2f-placement}.

\begin{table}[t]
  \footnotesize
    \caption{Host work trampolines in \sysname} \label{tab:design:trampolines}
    \centering
\begin{tabular}{ ll }
	\toprule
	\multicolumn{2}{l}{\textbf{RPC requests}} \\
    \texttt{RPC\_CALL}   & Incoming RPC requests \\
    \texttt{RPC\_REPLY}  & RPC requests and nested completions \\ \midrule
	\multicolumn{2}{l}{\textbf{Generic network traffic}} \\
    \texttt{RAW\_TCP}, \texttt{RAW\_UDP} & Packet for arbitrary TCP/UDP application  \\
    \texttt{BYPASS}   & Arbitrary packet (kernel only) \\ \midrule
	\multicolumn{2}{l}{\textbf{Scheduling control}} \\
    \texttt{DESCHED}  & Need to give up core, yield now \\
    \texttt{DEADLINE} & Deadline expired; used by timers \\ \midrule
	\multicolumn{2}{l}{\textbf{Coherence control}} \\
    \texttt{NACK}     & No request, try again \\
	\bottomrule
\end{tabular}
\end{table}

\textbf{Handler trampolines:} To build an ultra-low overhead runtime above
this basic protocol, \sysname introduces \emph{handler trampolines}:
the first word in each message passed to an application core by
\sysname is \emph{the address of the first instruction to execute} to
handle the message.   Each of these handlers is registered with
\sysname in advance by the application.

Conceptually, the trampoline demultiplexes an
incoming packet to a user-supplied software function, ensures a
core is ready to execute the function, unmarshals arguments into
registers, and calls the function itself.

In reality, as much of the trampoline as possible is executed in
hardware on the NIC. How much is left in software depends
on the capabilities of the NIC; in particular its ability to unmarshal
RPC arguments.  However, RPC protocol acceleration on NICs is well
understood, and in our implementation we show how to reduce the
software component of the trampoline in some cases to 3 machine
instructions (see \Cref{lst:mp:worker-loop}).

Note that this compromises neither safety nor isolation: the \sysname
NIC is trusted by the OS, and since messages are received by
user-space processes, a bad handler address only harms the application
which, itself, registered this address.  Indeed, this approach
drastically limits the chances for control-flow integrity
problems in the RPC stack.

An overview of different trampolines implemented in \sysname is shown in
\Cref{tab:design:trampolines}. Note that these are categories rather
than protocol identifiers, in practice each remote procedure would have
its own trampoline address registered.

\subsection{Context switching} \label{sec:design:ctx-switch}

\begin{figure}[t]
    \subcaptionbox{Caladan \label{fig:design:ctx-switch-caladan}}
        {\includegraphics{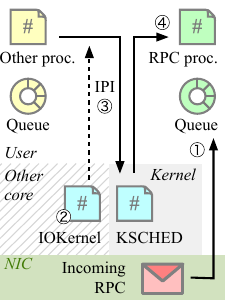}}
        \hfill
    \subcaptionbox{\sysname \label{fig:design:ctx-switch-lh}}
        {\includegraphics{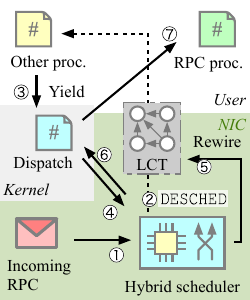}}
    \caption{Incoming request triggering core reclaim from a running task}
    \label{fig:design:sched-comparison}
\end{figure}

When a request arrives for an application without assigned cores, a core must
be reassigned to handle it.  \sysname employs several techniques to reassign
considerably faster than existing solutions; a comparison of \sysname against
Caladan is shown in \Cref{fig:design:sched-comparison}.

As discussed in \Cref{sec:design:sched}, the NIC is
responsible for detecting that core reassignment is needed, and
selecting a good core to reassign.
\sysname employs \emph{run-to-completion} scheduling in normal operation:
when the NIC decides that a domain needs to give up a CPU core for another
domain, it will request the domain to deschedule cooperatively instead of
dispatching new requests.  This allows us to implement a fast and cheap
\textbf{distributed context switching} between the CPU and NIC to reassign CPU
cores.

Each active \tftf channel corresponds to exactly one CPU core running one
worker thread and is handled by one \emph{\tftf unit} in the \sysname NIC.
Context switching involves not only reassigning a core, but may also
reallocate a \tftf unit to a different application, which entails a
change in state on the NIC and hence synchronization between NIC and CPU.

However, the CPU cache also holds state.  Reassigning an \tftf unit to a new
core while retaining the same physical addresses for its cache lines breaks
isolation, since a newly assigned process can hit cached request data of the
previous application.  We enforce isolation between applications in hardware by
\emph{aliasing} different physical addresses to the same \tftf unit, ensuring
that \tftf lines used by different processes thus have distinct cache tags.
During a context switch, the \tftf unit deactivates the outgoing thread's
address alias: further access to those lines will trigger a bus error.

The distributed context switch is shown in
\Cref{fig:design:ctx-switch-lh}.  \sysname reclaims a core from a
victim process by sending a \texttt{DESCHED} trampoline call
\circled{2} to the victim worker thread.  The victim must immediately
release the core via a
\texttt{yield} \texttt{ioctl} to enter the kernel \circled{3}.  If the
victim does not comply within a short time (e.g.\ 10ms), it is killed
via interrupt.

In the kernel, \texttt{yield} signals the NIC (via a special \tftf
channel) that the core is now in the kernel \circled{4} and hence no user
thread can access the
datapath. The NIC then \emph{rewires} the datapath channel \circled{5}
and signals to the core the new thread to switch to \circled{6}. The
CPU then dispatches that thread in userspace \circled{7}, along with
the new \tftf channel address and parity state, as a return from
\texttt{yield}.

\subsection{Policy-based scheduling} \label{sec:design:sched}

\begin{figure}[t]
    \includegraphics[width=\linewidth]{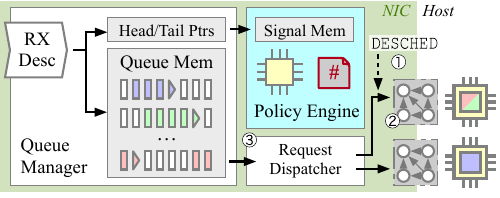}
    \caption{Hybrid scheduler in \sysname}
    \label{fig:design:sched-arch}
\end{figure}

In \sysname the OS delegates to the NIC the authority to reassign
cores to applications, since the latter holds relevant
\emph{network-side} information such as queue occupancy and request
age.  It also maintains necessary \emph{host-side} information:
the current assignment of cores to applications, and also \emph{if a core
is busy executing or waiting for a request} (via \tftf).  The
resulting \textbf{hybrid scheduler} is show in
\Cref{fig:design:sched-arch}.

The \emph{queue manager} enqueues decoded RPC requests in per-process
\emph{scheduler queues}, stored in the shared queue memory. It also exposes
queue states as scheduling signals for the policy engine. The \emph{request
dispatcher} pops queued requests from the queue manager and dispatches them to
\tftf units for each core for execution.

The request dispatcher does not make any decisions to change core assignments.
The \emph{policy engine}, a soft core with loadable policy from the host,
consumes signals exposed by the queue manager and updates assignments as
needed.

The precise scheduling policy is configured by the OS and runs on the
NIC, reacting to different \emph{scheduling signals} (application
run states, internal queue occupancy, core assignments, etc.).  We
describe our implementation of a policy engine in
\Cref{sec:impl:policy}, including several different policies we
have implemented.

An application can \emph{park} a core when it is idle by calling
\texttt{yield}.  The decision to park the core (rather than immediately
reassign it) is made by the scheduler, and the core idles in the kernel until
the NIC assigns it (typically using monitor-wait).

The policy engine sits directly \emph{in-band} of request routing and consumes
changes in scheduling signals in real time, allowing extremely fast responses
to signal changes.   In comparison, all existing user-level schedulers running
on a dedicated server CPU core can only observe scheduling signals
\emph{out-of-band} after requests arrive in host memory.  We evaluate this
benefit in \Cref{sec:eval:reassign}.

\subsection{Application Support} \label{sec:design:apps}

\sysname applications must respect the scheduling contract so that no work is
stranded.  We categorize all host work and discuss how \sysname supports
them.

For RPC applications, a \textbf{fiber-based RPC runtime} honors the scheduling
contract, exposes primitives to interact with the hardware, register RPC
handlers, send and receive messages, and provide other control flow features.

Once services are registered, the application spawns several worker threads
through the runtime, each running an even loop. The loop issues a load on the
receive cache-line, which the NIC completes once the scheduler dispatches an
event to the core the loop is running on.

An RPC handler may issue \textbf{nested RPC calls}.  A set of encoders assemble
the outgoing RPC call based on endpoint information provided by the handler.
The NIC delivers the response for an outgoing nested call back to the calling
handler. A \emph{call context} table in the NIC tracks the RPC endpoint and
process ID to deliver the response.

A thread waiting for a nested call reply should give up execution for other
useful work. The runtime supports this through a hybrid of stackful
\emph{fibers} and stackless \emph{callbacks}, providing both flexibility and
efficiency to user programs.  Our programming model follows
\citet{adya_cooperative_2002}.
To produce an awaitable future, the caller must run on a fiber: the runtime
parks the caller fiber to serve other requests.  When reply comes in, the
runtime resumes the waiting fiber again.

A nested response may trigger a callback, resembling continuation-passing
designs such as eRPC~\cite{kalia_datacenter_2019}.  Callbacks run on the main
stack of the worker thread, saving fiber setup and switching costs. It also
allows a nested call to outlive the caller.

A fiber may also wait on \textbf{locally satisfied futures}, fulfilled by another
fiber or callback.  This provides a way to coordinate asynchronous work within
a process, useful for applications with complicated call relationships that
cannot easily be expressed as direct await on nested calls, as seen in Raft
(\Cref{sec:impl:apps}).

The runtime provides per-core \textbf{timer wheels}~\cite{10.1145-37499.37504}
which can be triggered by the NIC using a \texttt{DEADLINE} trampoline call.
This can be used for deadlines for RPC calls: each asynchronous call arms a
timer whose callback fulfills the call's future with a \emph{timeout} result if
no reply has arrived.  It is also used for implementing timers for user-space
TCP stacks.

\textbf{Backward compatibility:} \label{par:design:partial} In cases where the
NIC hardware does not fully decode the transport protocol, a software
implementation can be used instead.

Instead of RPC requests, the NIC delivers transport packets over \tftf; the
scheduling policy inputs can become imprecise.  For example, a policy that
scales up an application after $n$ queued requests queued cannot distinguish an
ACK-only TCP segment carrying 0 requests, or a coalesced TCP segment carrying
10.
The application still has to honor the scheduling contract
(\Cref{sec:motivation}). For example, our memcached port in
\Cref{sec:impl:apps} drains all memcached work before pulling new TCP segments.

\section{Implementation} \label{sec:impl}

\begin{table}[t]
  \footnotesize \centering
\caption{OS operation times, Enzian vs x86} \label{tab:eval:lmbench}
\begin{tabular}{lcccc}
\toprule
\multirow{2}{*}{CPU} & \multicolumn{4}{c}{Operation time (\us{})} \\
\cmidrule(lr){2-5}
 & syscall & pipe & ctx switch & signal \\
\midrule
ThunderX-1 & 2.86 & 68.7 & 23.1 & 21.1 \\
Ryzen 9 7950X & 0.11 & 4.48 & 1.67 & 1.24 \\
\bottomrule
\end{tabular}

\end{table}

\begin{table}[t]
  \footnotesize \centering
\caption{\sysname FPGA utilization} \label{tab:eval:lh-fpga-util}
\setlength{\tabcolsep}{3pt}
\begin{tabular}{@{}lccccc@{}}
\toprule
\multirow{2}{*}[-.5\dimexpr\aboverulesep+\belowrulesep+\cmidrulewidth\relax]{Subsystem} & \multicolumn{4}{c}{Utilization (\%)} & \multirow{2}{*}[-.5\dimexpr\aboverulesep+\belowrulesep+\cmidrulewidth\relax]{\shortstack{Freq. \\ MHz}} \\
\cmidrule(lr){2-5}
 & FF & LUT & BRAM & URAM & \\
\midrule
Cache coherence & 10.7 & 19.0 & 11.0 & -- & 200, 322 \\
\tftf{} & 1.8 & 5.1 & 1.9 & -- & 200 \\
Packet processing & 5.9 & 7.7 & 0.2 & 2.2 & 200, 322 \\
Scheduler & 0.9 & 1.5 & 0.2 & 0.6 & 200 \\
Tracing & 6.8 & 6.8 & 11.6 & -- & 200, 300 \\
Plumbing & 1.0 & 2.2 & $<$0.1 & -- & 200 \\
\midrule
\textbf{Total} & 27.1 & 42.2 & 24.8 & 2.8 & --- \\
\bottomrule
\end{tabular}

\end{table}

We prototype \sysname on Enzian~\cite{cock_enzian_2022}, implementing the NIC
on one 100Gb/s interface.  To put the CPU costs in perspective, we time common
OS operations using lmbench3~\cite{mcvoy_lmbench_1996} and compare Enzian's
ThunderX-1 CPU against a modern AMD x86 server in \Cref{tab:eval:lmbench}.
In our prototype \sysname manages 4 CPU cores; \Cref{tab:eval:lh-fpga-util}
summarizes the \gls{fpga} resources it uses.

The prototype has a number of limitations we mention below.  However,
our goal is not to demonstrate a product-ready system, but instead to
validate the \sysname model. A full ASIC implementation
would support many more host cores, include TCP offload, and
accelerate RPC unmarshaling.  Moreover, the prototype is optimized for
access latency (as a proxy for CPU efficiency); a complete solution
would include a more traditional DMA path for bandwidth-intensive
connections.  In \Cref{sec:eval}, we show that our
prototype outperforms commercial NICs and recent research
systems on key metrics.

\subsection{NIC datapath} \label{sec:impl:datapath}

\sysname handles UDP-encapsulated RFC 5531 ONC-\gls{rpc} requests in hardware,
decoding network protocol headers and buffering the \gls{xdr} \gls{rpc} payload
on-NIC in SRAM; the host unmarshals the XDR message.
In practice, more unmarshaling could be done in
hardware~\cite{pourhabibi_optimus_2020,karandikar_hardware_2021}, but our
\sysname prototype focuses on accelerating \gls{rpc} dispatch instead,
implementing \gls{xdr} in software on the server CPU.

The NIC delivers \gls{rpc} requests with the \gls{xdr} message and a
\emph{reply context} token, used later by \gls{rpc} trampoline
to look up the saved IP address and port numbers of the client.

The reply context is allocated automatically on each request and freed on
reply in hardware, sufficient for handling the stateless UDP ONC-\gls{rpc} protocol.
For stateful protocols or authenticated sessions, the context table can
be expanded into full software-managed connection and session tracking.

We implement the queue memory in the scheduler with URAM that holds up
to 4096 outstanding requests. The application declares during
load time how large a queue it needs, with a default of 256.

\textbf{\tftf on Enzian:} \label{par:impl:mp}
Enzian uses 128B cache lines.  Each \tftf channel has two control
cache lines plus 12 overflow cache lines, allowing messages up to the
Ethernet MTU of 1500 bytes.  Each core has a pair of \tftf channels for
receive and send.
We isolate different processes that time-share \tftf
units by aliasing the \tftf channel's cache lines.  The NIC
allocates a unique \emph{domain code} for each application, XOR-ed
into the physical addresses according to coherence concurrency constraints
(\Cref{sec:appendix:2f2f-placement}).  The \tftf unit recovers the domain code of
an incoming memory request, mapping the request to the issuing process.

A simpler variant of \tftf uses a single cache line
with offer-ack-released sequence numbers to pass the \tftf channel parity bits
and target thread in the distributed context switch
(\Cref{sec:design:ctx-switch}), allowing an idle core to sleep using a
wait instruction (\Cref{par:impl:wfe}).

We note that \tftf can also be implemented on \gls{cxl} relatively easily.  The
sequence in \Cref{sec:design:deliver} can work unmodified under \gls{cxl} 3.0
with \texttt{Back-Invalidate}~\cite{chauhan_navigating_2023}. \tftf can
also be implemented on \gls{cxl} 1.1 with slight modifications to the
invalidation step (\circled{8} and \circled{11} in \Cref{fig:design:tftf}).

\textbf{Software TCP:} \label{par:impl:tcp} \sysname does not implement full
TCP offloading.  Integrating an existing offload
solution~\cite{he_easynet_2021} into \sysname would be straightforward and
orthogonal to \sysname's contribution in \gls{rpc} dispatch and scheduling.
Instead, we integrate the FreeBSD 15.1 TCP stack  with NewReno congestion
control for application support.  A \sysname shim layer supplies locking,
allocation, and timers.  Each process runs one copy of the stack.

The NIC provides a lightweight TCP hardware decoder that verifies
the checksum,  demultiplexes by flow, and delivers the segment as
a \texttt{RAW\_TCP} trampoline call.  A matching encoder checks the source port
and adds the checksum before sending.

The \sysname scheduling contract (\Cref{sec:motivation}) sometimes creates an
unwanted \emph{priority inversion} effect for software TCP: application work
has higher priority than protocol processing, so cores cannot drain
NIC-buffered segments to host memory fast enough under load.  The NIC then
drops incoming segments despite the TCP stack having enough buffer space in the
flow control window.  At present, we rely on TCP retransmissions to recover.

\subsection{Trampoline dispatch and generation} \label{sec:impl:trampolines}

A trampoline takes three arguments that track the state of the \tftf
channel: the current \tftf cache line base address, the base address
of an overflow cache line, and a state pointer.

\begin{listing}[t]
\caption{\sysname worker loop till dispatch} \label{lst:mp:worker-loop}
\begin{minipage}[t]{.49\columnwidth}
\begin{minted}{gas}
ldrb  w0, [x19, #104]
ldr   x1, [x19, #152]
eor   w2, w0, #1
lsl   w0, w0, #7
strb  w2, [x19, #104]
add   w0, w0, #0x300
add   x0, x1, w0, uxtw
\end{minted}
\end{minipage}\hfill
\begin{minipage}[t]{.49\columnwidth}
\begin{minted}{gas}
mov   x2, x19
add   x1, x1, #0x400
dmb   sy
~\tikzmark{rxload}~ldr   x3, [x0]
~\tikzmark{jumptop}~dmb   ld
~\tikzmark{jumpbottom}~blr   x3
\end{minted}
\end{minipage}%
\begin{tikzpicture}[remember picture, overlay]
  \path[blend mode=multiply, fill=yellow!20] ([yshift=1.7ex]pic cs:rxload) rectangle ([xshift={.49\columnwidth-1.2em}, yshift=-0.6ex]pic cs:rxload);
  \path[blend mode=multiply, fill=green!10] ([yshift=1.7ex]pic cs:jumptop) rectangle ([xshift={.49\columnwidth-1.2em}, yshift=-0.6ex]pic cs:jumpbottom);
\end{tikzpicture}%
\end{listing}

The \sysname runtime calls trampolines as shown in \Cref{lst:mp:worker-loop}:
it prepares the three required arguments in \texttt{x0}--\texttt{x2} and issues
a read (line 11) on the code pointer word in the \tftf control cache line.
The NIC returns the cache line with the trampoline.  The
runtime issues a barrier and calls into the returned trampoline with
\textit{2 instructions} (line 12-13).

\textbf{Generating an \gls{rpc} trampoline:} Most trampolines in
\Cref{tab:design:trampolines} are handwritten, while those for
ONC-RPC functions are generated from the \texttt{rpcgen}
\gls{idl} stub compiler, which emits a fully specialized \texttt{\gls{rpc}\_CALL}
trampoline that calls \gls{xdr} unmarshaling on the incoming \gls{rpc} message from the RX
\tftf channel and then invokes the handler inline.  After it returns,
the trampoline marshals the return message into the TX \tftf channel.

\subsection{Integration with Linux} \label{sec:impl:linux}

We implement a \sysname kernel module that exposes \texttt{/dev/\syslow0} as
the primary interface to the kernel.  The character device implements
\texttt{open} to register a process and \texttt{mmap} to register a worker
thread and map \tftf channels into userspace.  Registering \gls{rpc} services and
the cooperative yield are implemented as \texttt{ioctl}s.

\sysname worker threads run on managed CPU cores in the \texttt{SCHED\_FIFO}
scheduling class with higher priority than normal.  To avoid
starving work dispatched to the managed cores, we isolate them with
\texttt{isolcpus} to prevent normal tasks from being placed there, and
promote the deferred interrupt context \texttt{ksoftirqd} to higher
priority than \sysname applications to avoid starving IRQ handling.

When a \sysname worker thread receives a core to run on, we set its
affinity mask to \emph{one-hot}, forcing the thread to run on the
chosen core; this may migrate the thread as required.  When no core is
assigned, we set the thread to \texttt{TASK\_IDLE} to keep it in
uninterruptible sleep.

\textbf{Idle with monitor wait:} \label{par:impl:wfe} A parked core
sleeps waiting for an offer sequence number in the kernel ACT channel
(\Cref{par:impl:mp}).  On ARM this uses \texttt{ldxr/wfe}, similar to
\texttt{monitor/mwait} on x86.  When the NIC has a target for the core,
it publishes a new \emph{offer}, waking the parked core to activate the
target thread.  This mirrors Linux's idle path and does not require spinning.
The same park mechanism is also used for bootstrapping an \sysname-managed CPU
core.  The worker thread calls \texttt{yield} to enter the kernel and
suspend its CPU core, then waits on \emph{offer} for its first assignment.

\textbf{Kernel networking fallback:} \label{par:impl:bypass} When an incoming
packet is not matched against a registered UDP ONC-\gls{rpc} service or a TCP listen
port (\Cref{par:impl:tcp}), it is passed to a special \emph{bypass} \tftf
unit serviced by a kernel thread as a \texttt{BYPASS} trampoline
call that injects received packets into the normal kernel-mode
network stack, implementing an \texttt{\syslow0} device.  This slow-path
handles control protocols such as ARP and \emph{portmapper} ONC-\gls{rpc}
calls through this interface.

\subsection{Policy engine and implemented policies} \label{sec:impl:policy}

The policy engine in our prototype is implemented using
VexiiRiscv~\cite{vexiiriscv}, a RISC-V soft core tailored to FPGAs.

\begin{table}[t]
  \footnotesize \centering
    \caption{Scheduling signals for policy engine} \label{tab:impl:signals}
    \centering
\begin{tabular}{ ll }
	\toprule
	\multicolumn{2}{l}{\textbf{Per-core signals}} \\
    \texttt{owner},\texttt{lastOwner} & Process holding/just held this core \\
    \texttt{ready}           & Core blocked in receive \\ \midrule
	\multicolumn{2}{l}{\textbf{Per-process signals}} \\
    \texttt{maximum}         & Max degree of parallelism \\
    \texttt{arrivals}, \texttt{pops} & Queue occupancy counters \\
    \texttt{busyTicks}       & Ticks when process executed \\
    \texttt{expired}         & Deadline needs servicing \\ \midrule
    \multicolumn{2}{l}{\textbf{Derived signals, grouped by purpose}} \\
    Queue states             & \texttt{nonempty}, \texttt{vacant}, \texttt{congested} \\
    Core ownership           & \texttt{cores}, \texttt{lastOwned} \\
    Execution state          & \texttt{parked}, \texttt{idleOver} \\
	\bottomrule
\end{tabular}
\end{table}

\Cref{tab:impl:signals} lists all scheduling signals generated by the queue
manager for the policy engine.  Raw signals are ground truth corresponding
directly to system state.  Derived signals are computed from raw signals in
hardware to reduce overhead in the policy engine.
Using these signals, we replicate the \texttt{simple} policy from
Shenango~\cite{ousterhout_shenango_2019} in \sysname. Each process declares the
number of \emph{guaranteed} and \emph{spinning} cores. The policy allocates
cores based on queueing delay, parking idle cores and reassigning them to
congested applications.
A process whose deadline elapses sets the \texttt{expired} scheduling signal.
If it has no cores, the scheduling policy awards one to run the
\texttt{DEADLINE} trampoline.

\textbf{Specialized scheduling policies:} \label{par:impl:loadest} Shenango's
\texttt{simple} policy incurs switching overhead from sharing cores
via idle parking.  In \sysname we can support different,
application-tailored policies with no hardware change.

A second policy, \texttt{load\_est} is based on load-estimating core
arbitration in Arachne~\cite{qin_arachne_2018} and estimates the true
application load level by averaging \texttt{arrivals} over an 8ms sliding window.
It then awards cores according to the application load as a fraction
of the estimated load of all applications, keeping cores stationary and
arbitrating a single core to achieve the required ratio.  It respects the same
queue element age rule from \texttt{simple} to avoid starving a low-rate
service.

We evaluate the benefits of such flexibility in \Cref{sec:eval:colo} with
colocated memcached instances.

\subsection{Applications} \label{sec:impl:apps}

We use a simple \textbf{echo} \gls{rpc} handler for
microbenchmarks, and also evaluate on two real applications, Raft
and memcached.

\textbf{Raft}~\cite{ongaro_search_2014} is a concensus protocol that
exercises nested \gls{rpc} calls and timers.  We implement a small in-memory
key-value store based on \texttt{raft-rs}, the concensus core of the
high-performance distributed HTAP database TiDB~\cite{huang_tidb_2020},
and evaluate its performance in \Cref{sec:eval:deliver}.

Nodes maintain concensus by replicating client actions over the Raft log.  The
concensus core runs with 100~ms ticks.  A leader issues a heart beat every 3
ticks; a follower initiates an election when no heartbeat arrives for 10 to 19
ticks.

\begin{table}[t]
  \footnotesize \centering
\caption{Raft KV app ONC-\gls{rpc} calls} \label{tab:impl:raft-calls}
\begin{tabular}{ ll }
	\toprule
	\multicolumn{2}{l}{\textbf{PROG\_CLIENT: client KV calls}} \\
	\texttt{Put(key, value)} & $\rightarrow$ \texttt{(status, leader)} \\
	\texttt{Get(key)}        & $\rightarrow$ \texttt{(status, leader, result)} \\ \midrule
	\multicolumn{2}{l}{\textbf{PROG\_CTRL: timeline control calls}} \\
	\texttt{Transfer(to)}    & $\rightarrow$ \texttt{(status, leader)} \\
	\texttt{Isolate(node, on)}    & $\rightarrow$ \texttt{void} \\ \midrule
	\multicolumn{2}{l}{\textbf{PROG\_PEER: inter-node Raft messages}} \\
	\texttt{Call(msg)}       & $\rightarrow$ \texttt{option<CallReply>} \\
	\bottomrule
\end{tabular}
\end{table}

Each node exposes 5 ONC-\gls{rpc} calls (see \Cref{tab:impl:raft-calls}).
\texttt{Call} invokes one of 5 Raft peer \gls{rpc}s: \emph{Append},
\emph{Heartbeat}, \emph{Vote}, \emph{PreVote} that carries a proper reply, plus
\emph{TimeoutNow} that starts a vote round without a reply.  For \gls{rpc}
timeouts and heartbeats we use \sysname's \texttt{DEADLINE}-based timer
wheel.

Client call handlers reply after reaching quorum.  It does not directly issue
nested \gls{rpc} calls but instead waits on a \emph{locally satisfied future} for
quorum.  The Raft state machine makes \emph{Append} calls and satisfies the
quorum future once a majority of nodes reply.

\textbf{Memcached}~\cite{memcached} is a widely used in-memory cache and a
\emph{de-facto} standard for evaluating low-latency networking.  We port
memcached 1.6.37 to \sysname using the software
TCP stack, retaining the same client-facing binary wire protocol, and evaluate
the port extensively in \Cref{sec:eval:deliver}.

Upstream memcached implements libevent-based worker loops to advance
per-connection parsing state machines; each TCP connection is owned by a single
worker core. \sysname's TCP stack gets an application callback that may run on
any worker thread but guarantees exclusive access to per-connection parser
states without extra locks.  Our port finishes all memcached work before
pulling the next segment to satisfy the scheduling contract (\Cref{sec:motivation}).

\subsection{Use of LLM coding agents}

While most of the \textbf{hardware implementation} was written manually,
we used coding agents extensively in debugging and testing of the NIC,
tracing all aspects of the system for performance
measurements, latency breakdowns, and debugging.  Accompanying
trace analysis tools were also built with agents.
We used coding agents to optimize timing and physical implementation of
the FPGA design, adjusting floorplanning and fixing critical paths and
congestion, extending coverage of our RTL simulation suite, and
integrating the VexiiRiscv scheduling soft core.

The \textbf{software runtime} used agents to implement the
trampoline generator, TCP porting layer, and the \texttt{simple}
scheduling policy.  Agents helped to identify and eliminate overhead
in the accelerated dispatch path by instrumenting the kernel module and runtime and
writing analysis scripts.

For \textbf{evaluation}, the echo handler port to Caladan and Linux, the
memcached port to \sysname{}, and the Raft implementation were produced using
agents.  Caladan was ported to Enzian's AArch64 platform and instrumented
using coding agents, after which we identified and fixed several deficiencies
in our port in the baseline's favor.

All experiment orchestration and plotting scripts, including automation scripts
used to interact with the public Enzian cluster, are built with
agents.  Experiments were monitored with agents with a human
cross-check.

No AI tools were used in the text of the paper.

\section{Evaluation} \label{sec:eval}

We focus on four research questions about \sysname{}:
\begin{itemize}[nosep]
	\item \ref{sec:eval:deliver}: does \sysname deliver requests efficiently?
	\item \ref{sec:eval:reassign}: does \sysname also reassign a core quickly?
	\item \ref{sec:eval:colo}: do these translate to effective colocation?
	\item \ref{sec:eval:generality}: is \sysname general enough for applications?
\end{itemize}
\begin{table}[t]
    \footnotesize \centering
\caption{Enzian cluster hardware specification} \label{tab:eval:hw-setup}
\begin{tabular}{ ll }
	\toprule
	\multicolumn{2}{l}{\textbf{CPU: \gls{dut} and load generator}} \\
	Model       & Cavium ThunderX-1 48 x ARMv8 @ 1.9 GHz \\
	DRAM        & 4 x 32GB DDR4-2133 \\
	OS          & Ubuntu 24.04.2 LTS (Linux 6.8.0-146) \\
	\gls{dut} NIC     & Mellanox ConnectX-5 @ 100 Gb/s \\
	LoadGen NIC & Cavium ThunderX-1 @ 40 Gb/s \\ \midrule
	\multicolumn{2}{l}{\textbf{FPGA: \gls{dut}}} \\
	Model       & Xilinx \texttt{xcvu9p-flgb2104-3-e} \\
	NIC         & Xilinx CMAC @ 100 Gb/s \\ \midrule
	\multicolumn{2}{l}{\textbf{Cluster network}} \\
	Switches  & Wedge 100BF-65x (Ethernet, P4), fat-tree \\
	\bottomrule
\end{tabular}
\end{table}

We test \sysname (``\textbf{\sys}'') on the Enzian
cluster at ETH Z\"urich; the detailed configuration is in \Cref{tab:eval:hw-setup}.

We generate Facebook
USR~\cite{atikoglu_workload_2012} load for memcached
\emph{mutilate}~\cite{leverich_reconciling_2014}.  We report goodput and
generator-side latency as observed by packet captures on the generator host.
The load generator distributes load evenly over 100 client connections to
approximate real-world per-connection costs.
For Raft, we deploy 3 server nodes and one load generator node.  We implement a
Raft client with Linux networking in Rust and measure \gls{rtt} with the same
packet capture setup.

\textbf{Baselines:} We deploy Caladan (``\textbf{CS-A64}'') using the
\texttt{simple} policy, ported to Enzian and using the Mellanox CX-5 with the
DirectPath flow steering datapath unchanged. We rewrote Caladan's x86-only
assembly paths in its \texttt{KSCHED} scheduler and runtime and modified its
idle path to spin: upstream uses an x86-specific masked-IRQ
\texttt{monitor/mwait}, unsupported by ARM's \texttt{ldxr/wfe}. This favors
Caladan when comparing against \sysname's idle (\Cref{par:impl:wfe}).
We also deploy \textbf{DPDK} on Enzian with the MLX5 PMD, pinning application
threads to cores to avoid network blackouts.

Where useful, we also show the performance of Linux socket networking
(``\textbf{LIN}'').  We pin the application to the same 4 worker cores and
route NIC interrupts to these cores to faithfully account for network
processing.

For a fair comparison, we implement for all baselines equivalent RPC runtimes
to \sysname that dispatches handlers in software on long-lived threads.

\begin{figure*}[t]
    \centering
    \includegraphics{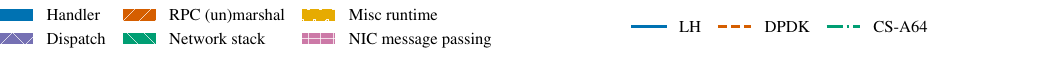}\par\vspace{2pt}
    \subcaptionbox{CPU cost breakdown \label{fig:eval:echo-unloaded-hot-breakdown}}
        {\includegraphics{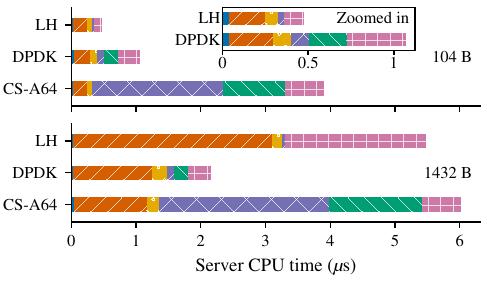}}
        \hfill
    \subcaptionbox{Unloaded request latency \label{fig:eval:echo-unloaded-hot-lat-cdf}}
        {\includegraphics{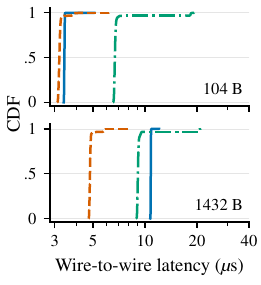}}
        \hfill
    \subcaptionbox{P99 latency vs.\ goodput \label{fig:eval:echo-loaded-lat-tput}}
        {\includegraphics{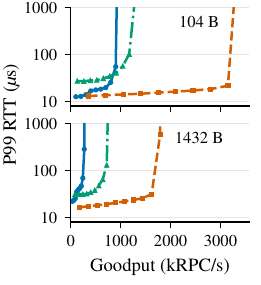}}
    \caption{Echo latency and throughput with 104 and 1432\,B payloads}
    \label{fig:eval:echo-hot}
\end{figure*}

\begin{figure*}[t]
    \centering
    \includegraphics{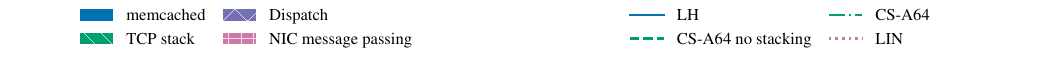}\par\vspace{2pt}
    \subcaptionbox{CPU cost breakdown \label{fig:eval:memcached-lat-breakdown}}
        {\includegraphics{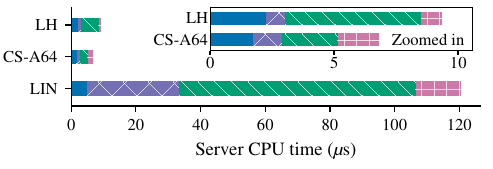}}
        \hfill
    \subcaptionbox{Unloaded \gls{rtt} \label{fig:eval:memcached-lat-cdf}}
        {\includegraphics{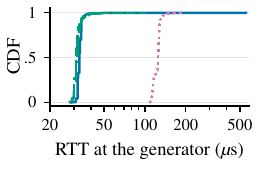}}
        \hfill
    \subcaptionbox{P99 latency vs.\ goodput \label{fig:eval:memcached-lat-tput}}
        {\includegraphics{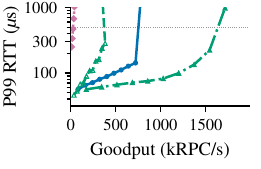}}
    \caption{Memcached latency and throughput}
    \label{fig:eval:memcached}
\end{figure*}

\subsection{Efficient work delivery} \label{sec:eval:deliver}

We compare \sysname's latency and throughput of work delivery against DPDK and
Caladan for echo, memcached, and Raft.
For latency measurements, generators offer \emph{closed-loop} load to avoid
queuing delay and measure median latency for 10,000 requests with 128 warmup.
For throughput, generators offer \emph{open-loop} load with Poisson arrivals
and measure for 60 seconds with 2 seconds warmup.  We report \emph{goodput} and
p99 tail latency (defined when loss $<1\%$).

\textbf{Echo:} The load generator sends requests of 104 B (small RPCs) and 1432
B (largest for MTU).
\Cref{fig:eval:echo-unloaded-hot-breakdown} breaks down CPU costs of one median
echo request into different mechanisms. For 104 B, RPC (un)marshaling and
handler execution costs all systems similarly at \char`~0.3 \us.  \sysname
eliminates Network protocol processing, which costs DPDK 0.22 \us and Caladan
0.97 \us. \sysname also minimizes Dispatch to 0.035 \us, the \textbf{3
instructions} to dispatch a trampoline call (\Cref{sec:design:deliver});
dispatch costs 0.105 \us for DPDK and 2.020 \us for Caladan.
In total, \sysname achieves 0.475 \us CPU time for echo, a 2.25x speedup
compared to DPDK at 1.07 \us and 8.22x against Caladan at 3.905 \us.

Larger 1432 B requests see higher latency for all systems. \sysname's large
increase in RPC (un)marshal and NIC message passing comes from \tftf paying
more roundtrips than PCIe DMA due to its smaller transfer size of a cache line.

\Cref{fig:eval:echo-unloaded-hot-lat-cdf} shows the distribution of echo
\emph{wire-to-wire} latency seen by the switch. \sysname achieves 3.413 \us
median latency for 104 B RPCs, slightly slower than DPDK at 3.191 \us but
faster than Caladan at 6.687 \us. For 1432 B RPCs, \sysname has worse median
latency of 10.792 \us against DPDK at 4.8 \us and Caladan at 9.09 \us.

\sysname's extra median wire latency over DPDK comes from a slower FPGA
NIC at 200~MHz: the ASIC-based ConnectX-5 NIC measures~\cite{mft} to 332 MHz,
giving lower wire latency.
Despite this disadvantage, \sysname shows better p99 tail latency at 104 B of
3.438 \us than both DPDK at 3.873 \us and Caladan at 18.401 \us; at 1432 B
\sysname still has tight p99 tail latency at 10.837 \us, lower than 20.511
\us of Caladan but higher than DPDK at 5.806 \us.

\Cref{fig:eval:echo-loaded-lat-tput} shows tail latency and goodput for all 4
cores as offered load increases.  For 104 B requests, \sysname maintains
\char`~20 \us \gls{rtt} \us until 700 kRPC/s, 77.7\% lower than DPDK of 3150
kRPC/s with comparable \gls{rtt}.  Caladan peaks at a higher throughput of 1170
kRPC/s, 67.1\% higher than \sysname, with a higher 101 \us \gls{rtt}.  Same
trends hold for 1432 B requests with \sysname peaking 270 kRPC/s at 285 \us,
lower than both Caladan of 720 kRPC/s (62.5\%) at 131 \us and DPDK of 1620
kRPC/s (83.3\%) at 32 \us.

\textbf{Memcached:} We backported response stacking to Caladan's memcached port
for a fair comparison (evaluated in
\Cref{fig:eval:memcached-lat-tput,fig:eval:memcached-lat-cdf}); other Caladan
memcached results are with stacking.  Since Caladan's port does not support
hashtable expansion, we set \texttt{hashpower} to 20 for all systems.

\Cref{fig:eval:memcached-lat-cdf} shows that \sysname achieves median latency
of 33 \us, 3.1\% higher than Caladan at 32 \us.  For p99 tail latency, \sysname
is 5\% faster at 38 \us than Caladan at 40 \us.  Both Caladan and \sysname
outperforms Linux with a median latency higher than 100 \us.  Our response
stacking on Caladan memcached had no impact on latency.

We break down CPU costs of one request in
\Cref{fig:eval:memcached-lat-breakdown}. \sysname shows lower Dispatch of 0.8
\us against Caladan at 1.2 \us; NIC message passing is also lower on \sysname
at 0.8 \us against 1.6 \us on Caladan. \sysname's TCP stack contributes 5.5
\us, slower than 2.3 \us of Caladan.  The \sysname TCP stack is
RFC-9293-compliant with congestion control; Caladan chose to omit congestion
control and adaptive TCP retransmission timers and naturally has less work.

\Cref{fig:eval:memcached-lat-tput} shows p99 tail latency (with 500 \us
SLO~\cite{belay_ix_2014}) as goodput increases.  \sysname achieves a sustained
goodput of 719 kreq/s at 142 \us, 53.4\% lower than Caladan at 1542 kreq/s peak
at 223 \us but 30x higher than Linux at 24 kreq/s at 469 \us. Response stacking
significantly improved throughput of memcached on Caladan.

\begin{figure}[t]
	\includegraphics{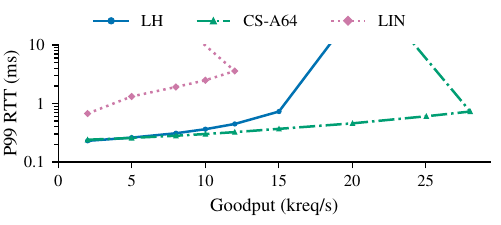}
	\caption{Raft latency at different goodput}
	\label{fig:eval:raft-tput}
\end{figure}

\textbf{Raft:} \Cref{fig:eval:raft-tput} shows p99 tail latency as goodput
increases.  At 2 kreq/s, \sysname has p99 latency of 230 \us, on par with
Caladan at 240 \us.  \sysname achieves a peak throughput of 15 kreq/s at 0.73
ms p99 tail latency, lower than Caladan's peak at 28 kreq/s at the same tail
latency.

Note that Raft's goodput decreases when overload.  The leader already
\emph{sheds} excessive load by declining requests when more than 256 are
outstanding replication, but shedding still requires CPU work and limits usable
throughput.

\textbf{Conclusion: \emph{\sysname delivers CPU work efficiently.}} It handles
104 B echo with a speedup of \textbf{2.25x} on DPDK and \textbf{8.22x} on
Caladan through efficient and predictable CPU-NIC message passing with \tftf
and minimal CPU dispatch overhead with specialized RPC trampolines
(\Cref{sec:design:deliver}), despite the FPGA prototype's slower NIC.

\sysname has higher latency and lower throughput for large requests. \tftf is
synchronous and requires more roundtrips for bigger messages, making it less
efficient than PCIe DMA for these cases. We note that \sysname targets small
RPCs; here it still shows usable performance.

\begin{figure*}[t]
    \centering
    \includegraphics{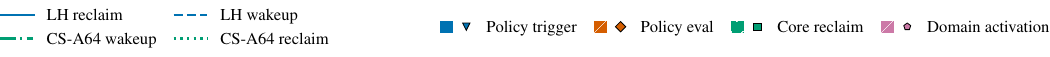}\par\vspace{2pt}
    \subcaptionbox{Wire-to-wire latency \label{fig:eval:echo-cold-lat-cdf}}
        {\includegraphics{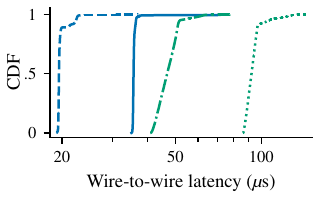}}
        \hfill
    \subcaptionbox{Context switching cost \label{fig:eval:echo-cold-lat-breakdown}}
        {\includegraphics{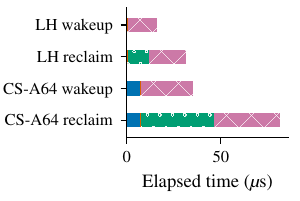}}
        \hfill
    \subcaptionbox{Per-request distribution \label{fig:eval:echo-cold-lat-dist}}
        {\includegraphics{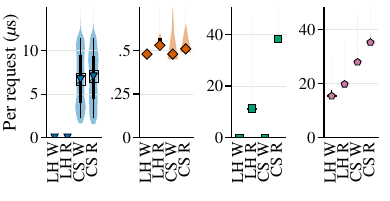}}
    \caption{Echo cold, waking a parked core and reclaiming a core from a running task}
    \label{fig:eval:echo-cold}
\end{figure*}

\subsection{Fast core reassignment} \label{sec:eval:reassign}

We compare \sysname's core reassignment costs against Caladan by breaking
down echo latency under two controlled cold scenarios.
In \textbf{wakeup}, the echo handler has 1 \emph{guaranteed} and 0
\emph{spinning} threads (\Cref{sec:impl:policy}); the handler relinquishes the
core when idle and has to be woken back up when requests come in.
In \textbf{reclaim}, we register alongside echo an unrelated handler with 4
\emph{spinning} and 3 \emph{guaranteed} cores, so all 4 worker cores will be
running the unrelated thread when echo is idle.  On an echo request, the
scheduler reclaims a core from the unrelated handler waiting for a request.

We skip warmup and still measure 10,000 cold echo requests, sending requests
for the unrelated handler as needed to deschedule echo.

\Cref{fig:eval:echo-cold-lat-cdf} shows \sysname achieves 19.521 \us cold
wire-to-wire median latency waking a handler on a parked core, 2.39x faster
than Caladan at 46.742 \us.  \sysname is also 2.59x faster reclaiming a core,
spending in median 35.644 \us against Caladan at 92.380 \us. At p99 tail,
\sysname is 2.72x better in wakeup (22.769 \us against 61.931 \us) and 3.33x
when a core has to be reclaimed (37.569 \us against 125.049 \us).

\Cref{fig:eval:echo-cold-lat-breakdown} breaks down context switching costs of
one median request for both Caladan and \sysname.  We see that \sysname has
lower domain activation cost of \char`~20 \us for compared to \char`~30 \us of
Caladan. Caladan's signal-based core reclaim adds 38.860 \us to the cold
latency, 3.43x more than the 11.313 \us cooperative reclaim latency of
\sysname.

We note that \Cref{fig:eval:echo-cold-lat-dist} shows Caladan's policy trigger
has an approximately 10 \us spread; this manifests as a slope around median in
\Cref{fig:eval:echo-cold-lat-cdf}. Such spread comes from Caladan's IOKernel
polling on the receive queues of inactive processes at 10 \us intervals.

\sysname invokes the scheduling policy \emph{in-band}, resulting in a
deterministic one-cycle policy trigger of 5 ns, a stark contrast against
Caladan's \emph{out-of-band} approach to observe incoming work \emph{after}
request delivery into DMA queues.

We also note that despite the policy engine being a 200 MHz RISC-V soft core,
policy evaluation on \sysname is identical to Caladan at 0.5 \us, showing an
effective reduction in policy engine load from scheduling signal generation in
hardware (\Cref{sec:design:sched,sec:impl:policy}).

\textbf{Conclusion: \emph{\sysname reassigns a CPU core quickly.}}  It has
\textbf{2.4x} faster wakeup and \textbf{2.6x} faster reclaim (\textbf{2.72x}
and \textbf{3.33x} at p99 tail). \sysname achieves this through its efficient
cooperative core reclaim (\Cref{sec:design:ctx-switch}) and \emph{in-band}
scheduling from the hybrid scheduler (\Cref{sec:design:sched}).

\begin{figure}[t]
	\includegraphics{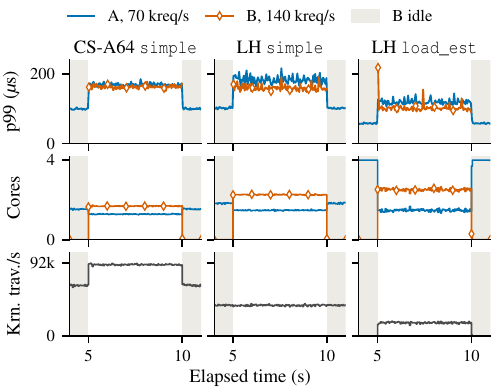}
	\caption{Timeline of colocated memcached instances}
	\label{fig:eval:memcached-colocation}
\end{figure}

\subsection{Effective colocation} \label{sec:eval:colo}

We demonstrate that \sysname's scheduler and fast core reassignment
allows effective colocation of latency-sensitive applications with higher CPU
efficiency and better tail latency.

\begin{table}[t]
	\centering \footnotesize
\caption{Memcached colocated latency and core utilization}
\label{tab:eval:memcached-colocation}
\centering
\begin{tabular}{lccccc}
\toprule
\multirow{2}{*}[-.5\dimexpr\aboverulesep+\belowrulesep+\cmidrulewidth\relax]{Setup} & \multirow{2}{*}[-.5\dimexpr\aboverulesep+\belowrulesep+\cmidrulewidth\relax]{A alone} & \multicolumn{2}{c}{Colocated} & \multirow{2}{*}[-.5\dimexpr\aboverulesep+\belowrulesep+\cmidrulewidth\relax]{\begin{tabular}{@{}c@{}}Kernel\\travers.\end{tabular}} & \multirow{2}{*}[-.5\dimexpr\aboverulesep+\belowrulesep+\cmidrulewidth\relax]{\begin{tabular}{@{}c@{}}Core\\util. \%\end{tabular}} \\
\cmidrule(lr){3-4}
 & & A & B & & \\
\midrule
CS-A64 \texttt{simple} & 100 & 169 & 163 & 1093\,k & 51 \\
LH \texttt{simple} & 102 & 183 & 160 & 583\,k & 62 \\
LH \texttt{load\_est} & 58 & 119 & 101 & 84\,k & 100 \\
\multicolumn{2}{l}{\emph{load estimate warmup}} & 125 & 273 &  &  \\
\bottomrule
\end{tabular}

\end{table}

\textbf{Memcached:} We deploy a 15-second scenario of two memcached instances,
\textbf{A} and \textbf{B}.  A receives a sustained 70 kreq/s for the whole 15
seconds; B receives 140 kreq/s from second 5 to 10 and stays idle otherwise. We
establish all 100 client connections and warm up both A and B for 2 seconds
before starting the scenario. We compare the scenario between \texttt{simple}
and \texttt{load\_est} (\Cref{par:impl:loadest}) on \sysname against
\texttt{simple} on Caladan.

\Cref{fig:eval:memcached-colocation} shows the timeline of tail latency and
core allocation throughout the scenario.  All three deployments show stable low
latency for A alone, increasing when B starts; \texttt{simple} on \sysname and
Caladan behaves very similarly.
\Cref{tab:eval:memcached-colocation} shows the exact numbers: \sysname
\texttt{simple} has the same tail latency as Caladan for A alone, matching
uncolocated results we showed earlier in \Cref{sec:eval:deliver}.  Colocated,
Caladan and \sysname under \texttt{simple} sees the same tail latency increase:
\char`~75 \us for A, \char`~60 \us for B.

Compared against \texttt{simple} on \sysname, the swap-in \texttt{load\_est}
reduces tail latency for A alone by 43.1\%.  When colocated, it reduces A's
latency by 35.0\% and B by 36.9\%. \texttt{load\_est} also shows a 100\% core
occupancy and an 85.6\% reduction in kernel traversals, using available CPU
cycles more efficiently.

\texttt{load\_est} achieves this by allocating cores proactively based on
estimated load. The \emph{load estimate warmup} period shows the imbalanced
case under stale estimate: the policy assigns 2 cores each to A and B, despite
B having double the load. This penalizes B: a spike is visible in
\Cref{fig:eval:memcached-colocation} at 5 seconds. Tail latency for both A and
B drops to optimal levels after warmup.

\begin{figure}[t]
	\includegraphics{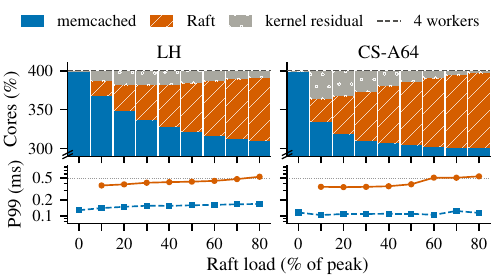}
	\caption{Core utilization for colocated Raft and memcached}
	\label{fig:eval:raft-colo}
\end{figure}

\textbf{Memcached and Raft:} We give memcached 400 kreq/s and measure core
utilization for Raft and memcached as we increase Raft's load, in ratio of peak
from \Cref{sec:eval:deliver}. \emph{Kernel residual}, the gap to full 400\%
core utilization, corresponds to context switching costs.
We use the \texttt{simple} policy and the reclaim setup shown earlier in
\Cref{sec:eval:reassign}: memcached gets 4 \emph{spinning} and 3
\emph{guaranteed} cores; Raft is single-threaded and receives 1
\emph{guaranteed} and 0 \emph{spinning} cores.  This allows memcached to spin
on all 4 worker cores when Raft receives no load, minimizing idle time.

\Cref{fig:eval:raft-colo} shows core allocation and tail latency as we increase
Raft's load from 0\% to 80\%. Total core utilization drops as Raft starts, as
it must reclaim a core from memcached.  When Raft's load approaches
saturation, \texttt{simple} parks the Raft core less frequently; total
utilization thus goes back towards 400\%. \sysname reaches highest
\emph{kernel residual} of 4.75\% (19\% out of 400\%), 48\% lower than Caladan
at 9.25\%.

\textbf{Conclusion: \emph{\sysname colocates applications effectively.}}  With
the same \texttt{simple} policy, \sysname reduces context switch overhead by
\textbf{48\%} for colocated Raft and memcached, achieving better efficiency
than Caladan through lower context switching costs and in-band policy trigger
with \textbf{no dedicated scheduling core}.
The runtime-loaded, application-specialized \texttt{load\_est} policy achieves
more than \textbf{35\%} tail latency reduction and reduces core transitions by
\textbf{85.6\%}, demonstrating the benefit of the reconfigurable policy engine
(\Cref{sec:design:sched}).

\begin{figure}[t]
	\includegraphics{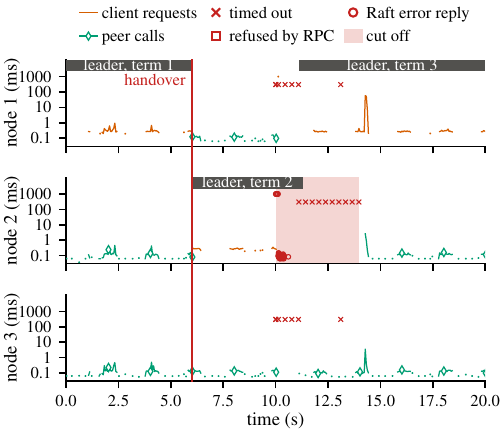}
	\caption{Timeline of three Raft nodes}
	\label{fig:eval:raft-timeline}
\end{figure}

\subsection{Application generality} \label{sec:eval:generality}

\Cref{sec:eval:deliver} showed that \sysname supports echo and Raft natively.
It also supports memcached, an existing TCP application, in backward
compatibility mode.
We demonstrate that \sysname supports complicated RPC call patterns by
injecting faults into the Raft cluster and observing if it recovers. The client
sends a 2 kreq/s burst for 0.6 seconds every 2 seconds for a total of 20
seconds. We script two faults with control calls \Cref{tab:impl:raft-calls}: a
\texttt{Transfer} at 6 seconds from node 1 to 2, and an \texttt{Isolate} to
partition cluster, isolating node 2 between 10 to 14 seconds.

\Cref{fig:eval:raft-timeline} shows client and peer call p99 tail latencies
throughout the scenario.  Normally, the leader handles client calls and
replicates to the two followers, sending periodic heartbeats every 300~ms (3
ticks) to the followers when idle.
The cluster survives the two injected fault cases: a successful leader change
to node 2, and a re-election of node 1 when node 2 as leader was isolated.  The
client gets correctly redirected to the current leader when a change happens.

\begin{figure}[t]
	\centering
	\subcaptionbox{Node 1 commit \label{fig:eval:raft-breakdown-commit}}
		{\includegraphics{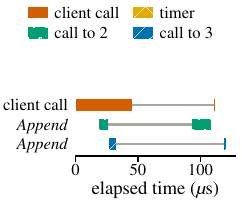}}%
	\hfill
	\subcaptionbox{Node 1 starts an election \label{fig:eval:raft-breakdown-election}}
		{\includegraphics{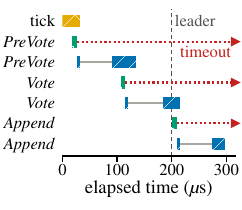}}
	\caption{Raft client request breakdown}
	\label{fig:eval:raft-breakdown}
\end{figure}

\Cref{fig:eval:raft-breakdown} breaks down a normal transaction and an
election.
The client handler launches the Raft state machine, which makes nested calls.
It then waits for majority through a \emph{locally satisfied future}
(\Cref{sec:design:apps}): peer call replies advance the state machine,
satisfying the future once majority is reached. The second follower's reply is
not needed for the quorum and can arrive after replying to the client.

Recovery from an isolated leader relies on the follower initiating a vote on
timer expiry with \emph{PreVote} and \emph{Vote}. Call timeouts are tracked
using timers as well.

\textbf{Conclusion: \emph{\sysname supports real applications.}}  Software TCP
supports existing applications like memcached, while the fiber RPC runtime
enables proper fault recovery of Raft with complicated nesting, long waiting,
and timers.

\section{Conclusion} \label{sec:conclusion}

Kernel-bypass networking decouples work delivery from core allocation, trading
scheduling flexibility for performance. \sysname reunites them through
synchronous communication over cache-coherence: the NIC participates directly
in OS scheduling.
Our prototype demonstrates significant reductions in CPU overhead for both the
hot and cold paths.  It also efficiently colocates latency-sensitive
applications without dedicating a host CPU core to scheduling.
\sysname shows how cache-coherence fundamentally changes how devices interact
with the CPU, allowing them to be truly \emph{part of the OS} and opening up
new possibilities for higher efficiency and flexibility.

\appendix

\section{\tftf{} cache line placement} \label{sec:appendix:2f2f-placement}

We outlined in \Cref{sec:design:deliver} how the \sysname{} NIC passes a prepared
request to a single CPU core through cache lines with \tftf{}.  Supporting
multiple CPU cores pulling requests at the same time requires special care in
placing these cache lines.

The FPGA on the Enzian platform,
on which our \sysname prototype is implemented, serves cache-coherent
accesses with directory units~\cite{ramdas_cckit_2023}.  The \tftf units
handle cache coherence traffic through the directory unit's application
interfaces. Each directory unit can handle up to one cache refill, one
writeback, and one invalidate (\lci{}) request in-flight at the same time.

\tftf units can block a CPU-initiated cache refill up to the ECI
architectural timeout to allow fast message passing without polling. It is thus
crucial that blocking cache line transfers do not incur \emph{head-of-line
blocking}: when one blocking refill is queued behind another, the second refill
is not visible to the \tftf unit.  The \tftf unit can thus further delay the
refill beyond the architectural timeout, resulting in a machine check. \tftf{}
also requires \lci{} of the opposite control cache line before responding to a
load on the current cache line.  Without careful cache line placement,
invalidation traffic queued behind blocking reads can result in a deadlock.

To avoid these adverse effects, we model the concurrency of Enzian's directory
units with a \emph{coloring} model.  Each unit imposes a color on a set of
cache lines: lines of the same color cannot host multiple cache lines that may
block at the same time.

Each \tftf{} channel pair, as used by a core in \sysname{}, has 4 control cache
lines that may block.  These control cache lines depend on being able to
invalidate their overflow cache lines; as a result, overflow cache lines also
need independent progress.  As a result, each channel pair has a \emph{color
signature} of 5 colors.  Only when two signatures are compatible, i.e.~when no
two blocking cache lines end up on the same color, are they admissible at the
same time.

The ECI infrastructure instantiates in total 64 units. The whole physical
address space is thus divided into 64 colors.  With 5 colors per channel pair and additional
power-of-2 address decoding requirements,
the \sysname{} implementation of \tftf{} on ECI can support at most 8
independent channel pairs operating simultaneously free of HOL blocking.

\begin{table}[t]
\caption{\tftf{} cache line offsets on Enzian} \label{tab:exec:2f2f-mapping}
\centering
\begin{tabular}{ ll }
	\toprule
	\multicolumn{2}{l}{\textbf{Worker block prefixes}} \\
	\multicolumn{2}{l}{
		\texttt{0x0},
		\texttt{0x4000},
		\texttt{0x200000},
		\texttt{0x204000},} \\
	\multicolumn{2}{l}{
		\texttt{0x802000},
		\texttt{0x806000},
		\texttt{0xa02000},
		\texttt{0xa06000}} \\ \midrule
	\multicolumn{2}{l}{\textbf{RX Channel}} \\
	Control  & \texttt{+0x300}, \texttt{+0x380}  \\
	Overflow & \texttt{+0x400} -- \texttt{+0x980}   \\ \midrule
	\multicolumn{2}{l}{\textbf{TX Channel}} \\
	Control  & \texttt{+0x1300}, \texttt{+0x1380}  \\
	Overflow & \texttt{+0x1400} -- \texttt{+0x1980}   \\ \bottomrule
\end{tabular}
\end{table}

We search exhaustively the admissible color signatures under the requirement
that the individual cache line placement in each channel pair should stay the
same.  We found an allowed layout with 8 admissible channel pairs; the exact
prefixes are shown in \Cref{tab:exec:2f2f-mapping}.  For the \sysname{}
prototype on Enzian, we select 5 of these prefixes to accommodate the 4 worker
cores and one bypass channel (\Cref{sec:impl}).

We note that this limitation in parallelism comes from the ECI infrastructure:
\sysname{} can support more cores with a redesign of the FPGA-side directory
that supports more in-flight request tracking.  Different cache coherence
interconnects such as \gls{cxl}~\cite{cxl_consortium_compute_2022} can impose
different and often more generous limits.

\bibliography{ref}

@inproceedings{cock_enzian_2022,
	address = {Lausanne Switzerland},
	title = {Enzian: an open, general, {CPU}/{FPGA} platform for systems software research},
	isbn = {978-1-4503-9205-1},
	shorttitle = {Enzian},
	url = {https://dl.acm.org/doi/10.1145/3503222.3507742},
	doi = {10.1145/3503222.3507742},
	language = {en},
	urldate = {2022-09-27},
	booktitle = {Proceedings of the 27th {ACM} {International} {Conference} on {Architectural} {Support} for {Programming} {Languages} and {Operating} {Systems}},
	publisher = {ACM},
	author = {Cock, David and Ramdas, Abishek and Schwyn, Daniel and Giardino, Michael and Turowski, Adam and He, Zhenhao and Hossle, Nora and Korolija, Dario and Licciardello, Melissa and Martsenko, Kristina and Achermann, Reto and Alonso, Gustavo and Roscoe, Timothy},
	month = feb,
	year = {2022},
	pages = {434--451},
}

@inproceedings{kuchler_dandelion_2025,
author = {Kuchler, Tom and Li, Pinghe and Zhang, Yazhuo and Cvetkovi{\'c}, Lazar and Goranov, Boris and Stocker, Tobias and Thomm, Leon and Kalbermatter, Simone and Notter, Tim and Lattuada, Andrea and Klimovic, Ana},
title = {Unlocking True Elasticity for the Cloud-Native Era with Dandelion},
year = {2025},
isbn = {9798400718700},
publisher = {Association for Computing Machinery},
address = {New York, NY, USA},
url = {https://doi.org/10.1145/3731569.3764803},
doi = {10.1145/3731569.3764803},
booktitle = {Proceedings of the ACM SIGOPS 31st Symposium on Operating Systems Principles},
pages = {944–961},
numpages = {18},
location = {Seoul, Republic of Korea},
series = {SOSP '25}
}

@inproceedings{seemakhupt_cloud-scale_2023,
	address = {Koblenz Germany},
	title = {A {Cloud}-{Scale} {Characterization} of {Remote} {Procedure} {Calls}},
	isbn = {9798400702297},
	url = {https://dl.acm.org/doi/10.1145/3600006.3613156},
	doi = {10.1145/3600006.3613156},
	language = {en},
	urldate = {2024-01-10},
	booktitle = {Proceedings of the 29th {Symposium} on {Operating} {Systems} {Principles}},
	publisher = {ACM},
	author = {Seemakhupt, Korakit and Stephens, Brent E. and Khan, Samira and Liu, Sihang and Wassel, Hassan and Yeganeh, Soheil Hassas and Snoeren, Alex C. and Krishnamurthy, Arvind and Culler, David E. and Levy, Henry M.},
	month = oct,
	year = {2023},
	pages = {498--514},
}

@inproceedings{lazarev_dagger_2021,
	address = {Virtual USA},
	title = {Dagger: efficient and fast {RPCs} in cloud microservices with near-memory reconfigurable {NICs}},
	isbn = {978-1-4503-8317-2},
	shorttitle = {Dagger},
	url = {https://dl.acm.org/doi/10.1145/3445814.3446696},
	doi = {10.1145/3445814.3446696},
	language = {en},
	urldate = {2024-01-15},
	booktitle = {Proceedings of the 26th {ACM} {International} {Conference} on {Architectural} {Support} for {Programming} {Languages} and {Operating} {Systems}},
	publisher = {ACM},
	author = {Lazarev, Nikita and Xiang, Shaojie and Adit, Neil and Zhang, Zhiru and Delimitrou, Christina},
	month = apr,
	year = {2021},
	pages = {36--51},
}

@inproceedings{karandikar_hardware_2021,
	address = {Virtual Event Greece},
	title = {A {Hardware} {Accelerator} for {Protocol} {Buffers}},
	isbn = {978-1-4503-8557-2},
	url = {https://dl.acm.org/doi/10.1145/3466752.3480051},
	doi = {10.1145/3466752.3480051},
	language = {en},
	urldate = {2024-06-21},
	booktitle = {{MICRO}-54: 54th {Annual} {IEEE}/{ACM} {International} {Symposium} on {Microarchitecture}},
	publisher = {ACM},
	author = {Karandikar, Sagar and Leary, Chris and Kennelly, Chris and Zhao, Jerry and Parimi, Dinesh and Nikolic, Borivoje and Asanovic, Krste and Ranganathan, Parthasarathy},
	month = oct,
	year = {2021},
	pages = {462--478},
}

@inproceedings{humphries_ghost_2021,
	address = {Virtual Event Germany},
	title = {{ghOSt}: {Fast} \& {Flexible} {User}-{Space} {Delegation} of {Linux} {Scheduling}},
	isbn = {978-1-4503-8709-5},
	shorttitle = {{ghOSt}},
	url = {https://dl.acm.org/doi/10.1145/3477132.3483542},
	doi = {10.1145/3477132.3483542},
	language = {en},
	urldate = {2024-07-15},
	booktitle = {Proceedings of the {ACM} {SIGOPS} 28th {Symposium} on {Operating} {Systems} {Principles}},
	publisher = {ACM},
	author = {Humphries, Jack Tigar and Natu, Neel and Chaugule, Ashwin and Weisse, Ofir and Rhoden, Barret and Don, Josh and Rizzo, Luigi and Rombakh, Oleg and Turner, Paul and Kozyrakis, Christos},
	month = oct,
	year = {2021},
	pages = {588--604},
}

@inproceedings{schuh_cc-nic_2024,
	address = {La Jolla CA USA},
	title = {{CC}-{NIC}: a {Cache}-{Coherent} {Interface} to the {NIC}},
	isbn = {9798400703720},
	shorttitle = {{CC}-{NIC}},
	url = {https://dl.acm.org/doi/10.1145/3617232.3624868},
	doi = {10.1145/3617232.3624868},
	language = {en},
	urldate = {2024-07-15},
	booktitle = {Proceedings of the 29th {ACM} {International} {Conference} on {Architectural} {Support} for {Programming} {Languages} and {Operating} {Systems}, {Volume} 1},
	publisher = {ACM},
	author = {Schuh, Henry N. and Krishnamurthy, Arvind and Culler, David and Levy, Henry M. and Rizzo, Luigi and Khan, Samira and Stephens, Brent E.},
	month = apr,
	year = {2024},
	pages = {52--68},
}

@inproceedings{zhang_demikernel_2021,
	address = {Virtual Event Germany},
	title = {The {Demikernel} {Datapath} {OS} {Architecture} for {Microsecond}-scale {Datacenter} {Systems}},
	isbn = {978-1-4503-8709-5},
	url = {https://dl.acm.org/doi/10.1145/3477132.3483569},
	doi = {10.1145/3477132.3483569},
	language = {en},
	urldate = {2024-07-11},
	booktitle = {Proceedings of the {ACM} {SIGOPS} 28th {Symposium} on {Operating} {Systems} {Principles}},
	publisher = {ACM},
	author = {Zhang, Irene and Raybuck, Amanda and Patel, Pratyush and Olynyk, Kirk and Nelson, Jacob and Leija, Omar S. Navarro and Martinez, Ashlie and Liu, Jing and Simpson, Anna Kornfeld and Jayakar, Sujay and Penna, Pedro Henrique and Demoulin, Max and Choudhury, Piali and Badam, Anirudh},
	month = oct,
	year = {2021},
	pages = {195--211},
}

@inproceedings{schneider_fpspin_2025,
	title = {{FPsPIN}: {An} {FPGA}-{Based} {Open}-{Hardware} {Research} {Platform} for {Processing} in the {Network}},
	issn = {2332-5569},
	shorttitle = {{FPsPIN}},
	url = {https://ieeexplore.ieee.org/document/11244766},
	doi = {10.1109/HOTI66940.2025.00023},
	urldate = {2026-11-18},
	booktitle = {2025 {IEEE} {Symposium} on {High}-{Performance} {Interconnects} ({HOTI})},
	author = {Schneider, Timo and Xu, Pengcheng and Hoefler, Torsten},
	month = aug,
	year = {2025},
	note = {ISSN: 2332-5569},
	pages = {1--11},
}

@misc{ruzhanskaia_rethinking_2024,
	title = {Rethinking {Programmed} {I}/{O} for {Fast} {Devices}, {Cheap} {Cores}, and {Coherent} {Interconnects}},
	url = {http://arxiv.org/abs/2409.08141},
	language = {en},
	urldate = {2024-09-23},
	publisher = {arXiv},
	author = {Ruzhanskaia, Anastasiia and Xu, Pengcheng and Cock, David and Roscoe, Timothy},
	month = sep,
	year = {2024},
	note = {arXiv:2409.08141 [cs]},
}

@inproceedings{ousterhout_shenango_2019,
	title = {Shenango: {Achieving} {High} \{{CPU}\} {Efficiency} for {Latency}-sensitive {Datacenter} {Workloads}},
	isbn = {978-1-931971-49-2},
	shorttitle = {Shenango},
	url = {https://www.usenix.org/conference/nsdi19/presentation/ousterhout},
	language = {en},
	urldate = {2024-09-22},
	author = {Ousterhout, Amy and Fried, Joshua and Behrens, Jonathan and Belay, Adam and Balakrishnan, Hari},
	year = {2019},
	pages = {361--378},
}

@inproceedings{fried_caladan_2020,
	title = {Caladan: {Mitigating} {Interference} at {Microsecond} {Timescales}},
	isbn = {978-1-939133-19-9},
	shorttitle = {Caladan},
	url = {https://www.usenix.org/conference/osdi20/presentation/fried},
	language = {en},
	urldate = {2024-09-22},
	author = {Fried, Joshua and Ruan, Zhenyuan and Ousterhout, Amy and Belay, Adam},
	year = {2020},
	pages = {281--297},
}

@inproceedings{kaffes_shinjuku_2019,
	title = {Shinjuku: {Preemptive} {Scheduling} for \{usecond-scale\} {Tail} {Latency}},
	isbn = {978-1-931971-49-2},
	shorttitle = {Shinjuku},
	url = {https://www.usenix.org/conference/nsdi19/presentation/kaffes},
	language = {en},
	urldate = {2024-09-20},
	author = {Kaffes, Kostis and Chong, Timothy and Humphries, Jack Tigar and Belay, Adam and Mazières, David and Kozyrakis, Christos},
	year = {2019},
	pages = {345--360},
}

@inproceedings{humphries_wave_2025,
	address = {New York, NY, USA},
	series = {{ASPLOS} '25},
	title = {Wave: {Offloading} {Resource} {Management} to {SmartNIC} {Cores}},
	isbn = {979-8-4007-1080-3},
	shorttitle = {Wave},
	url = {https://dl.acm.org/doi/10.1145/3676642.3736113},
	doi = {10.1145/3676642.3736113},
	urldate = {2026-11-08},
	booktitle = {Proceedings of the 30th {ACM} {International} {Conference} on {Architectural} {Support} for {Programming} {Languages} and {Operating} {Systems}, {Volume} 3},
	publisher = {Association for Computing Machinery},
	author = {Humphries, Jack Tigar and Natu, Neel and Kaffes, Kostis and Novaković, Stanko and Turner, Paul and Levy, Henry M. and Culler, David and Kozyrakis, Christos},
	month = aug,
	year = {2025},
	pages = {264--281},
}

@misc{zhang_rpcacc_2024,
	title = {{RPCAcc}: {A} {High}-{Performance} and {Reconfigurable} {PCIe}-attached {RPC} {Accelerator}},
	shorttitle = {{RPCAcc}},
	url = {http://arxiv.org/abs/2411.07632},
	doi = {10.48550/arXiv.2411.07632},
	urldate = {2024-12-03},
	publisher = {arXiv},
	author = {Zhang, Jie and Huang, Hongjing and Xu, Xuzheng and Li, Xiang and Zhao, Jieru and Liu, Ming and Wang, Zeke},
	month = nov,
	year = {2024},
	note = {arXiv:2411.07632},
}

@misc{cxl_consortium_compute_2022,
	title = {Compute {Express} {Link} ({CXL})},
	url = {https://computeexpresslink.org/wp-content/uploads/2024/02/CXL-3.0-Specification.pdf},
	language = {en},
	author = {CXL Consortium},
	month = aug,
	year = {2022},
}

@inproceedings{jang_specialized_2020,
	address = {Valencia, Spain},
	title = {A {Specialized} {Architecture} for {Object} {Serialization} with {Applications} to {Big} {Data} {Analytics}},
	copyright = {https://ieeexplore.ieee.org/Xplorehelp/downloads/license-information/IEEE.html},
	isbn = {978-1-72814-661-4},
	url = {https://ieeexplore.ieee.org/document/9138939/},
	doi = {10.1109/ISCA45697.2020.00036},
	language = {en},
	urldate = {2024-12-04},
	booktitle = {2020 {ACM}/{IEEE} 47th {Annual} {International} {Symposium} on {Computer} {Architecture} ({ISCA})},
	publisher = {IEEE},
	author = {Jang, Jaeyoung and Jung, Sung Jun and Jeong, Sunmin and Heo, Jun and Shin, Hoon and Ham, Tae Jun and Lee, Jae W.},
	month = may,
	year = {2020},
	pages = {322--334},
}

@inproceedings{pourhabibi_optimus_2020,
	address = {Lausanne Switzerland},
	title = {Optimus {Prime}: {Accelerating} {Data} {Transformation} in {Servers}},
	isbn = {978-1-4503-7102-5},
	shorttitle = {Optimus {Prime}},
	url = {https://dl.acm.org/doi/10.1145/3373376.3378501},
	doi = {10.1145/3373376.3378501},
	language = {en},
	urldate = {2024-12-04},
	booktitle = {Proceedings of the {Twenty}-{Fifth} {International} {Conference} on {Architectural} {Support} for {Programming} {Languages} and {Operating} {Systems}},
	publisher = {ACM},
	author = {Pourhabibi, Arash and Gupta, Siddharth and Kassir, Hussein and Sutherland, Mark and Tian, Zilu and Drumond, Mario Paulo and Falsafi, Babak and Koch, Christoph},
	month = mar,
	year = {2020},
	pages = {1203--1216},
}

@inproceedings{pourhabibi_cerebros_2021,
	address = {Virtual Event Greece},
	title = {Cerebros: {Evading} the {RPC} {Tax} in {Datacenters}},
	isbn = {978-1-4503-8557-2},
	shorttitle = {Cerebros},
	url = {https://dl.acm.org/doi/10.1145/3466752.3480055},
	doi = {10.1145/3466752.3480055},
	language = {en},
	urldate = {2024-12-04},
	booktitle = {{MICRO}-54: 54th {Annual} {IEEE}/{ACM} {International} {Symposium} on {Microarchitecture}},
	publisher = {ACM},
	author = {Pourhabibi, Arash and Sutherland, Mark and Daglis, Alexandros and Falsafi, Babak},
	month = oct,
	year = {2021},
	pages = {407--420},
}

@inproceedings{ibanez_nanopu_2021,
	title = {The {nanoPU}: {A} {Nanosecond} {Network} {Stack} for {Datacenters}},
	isbn = {978-1-939133-22-9},
	shorttitle = {The {nanoPU}},
	url = {https://www.usenix.org/conference/osdi21/presentation/ibanez},
	language = {en},
	urldate = {2024-12-05},
	author = {Ibanez, Stephen and Mallery, Alex and Arslan, Serhat and Jepsen, Theo and Shahbaz, Muhammad and Kim, Changhoon and McKeown, Nick},
	year = {2021},
	pages = {239--256},
}

@inproceedings{eran_nica_2019,
	title = {\{{NICA}\}: {An} {Infrastructure} for {Inline} {Acceleration} of {Network} {Applications}},
	isbn = {978-1-939133-03-8},
	shorttitle = {\{{NICA}\}},
	url = {https://www.usenix.org/conference/atc19/presentation/eran},
	language = {en},
	urldate = {2024-12-05},
	author = {Eran, Haggai and Zeno, Lior and Tork, Maroun and Malka, Gabi and Silberstein, Mark},
	year = {2019},
	pages = {345--362},
}

@misc{intel_intel_2012,
	type = {Technical {Brief}},
	title = {Intel® {Data} {Direct} {I}/{O} {Technology} ({Intel}® {DDIO}):   {A} {Primer}},
	url = {https://www.intel.com/content/dam/www/public/us/en/documents/technology-briefs/data-direct-i-o-technology-brief.pdf},
	language = {en},
	urldate = {2024-12-23},
	author = {Intel},
	month = feb,
	year = {2012},
}

@inproceedings{yuan_dont_2021,
	title = {Don’t {Forget} the {I}/{O} {When} {Allocating} {Your} {LLC}},
	url = {https://ieeexplore.ieee.org/document/9499850/?arnumber=9499850},
	doi = {10.1109/ISCA52012.2021.00018},
	urldate = {2024-12-23},
	booktitle = {2021 {ACM}/{IEEE} 48th {Annual} {International} {Symposium} on {Computer} {Architecture} ({ISCA})},
	author = {Yuan, Yifan and Alian, Mohammad and Wang, Yipeng and Wang, Ren and Kurakin, Ilia and Tai, Charlie and Kim, Nam Sung},
	month = jun,
	year = {2021},
	note = {ISSN: 2575-713X},
	pages = {112--125},
}

@inproceedings{marty_snap_2019,
	address = {Huntsville Ontario Canada},
	title = {Snap: a microkernel approach to host networking},
	isbn = {978-1-4503-6873-5},
	shorttitle = {Snap},
	url = {https://dl.acm.org/doi/10.1145/3341301.3359657},
	doi = {10.1145/3341301.3359657},
	language = {en},
	urldate = {2025-01-10},
	booktitle = {Proceedings of the 27th {ACM} {Symposium} on {Operating} {Systems} {Principles}},
	publisher = {ACM},
	author = {Marty, Michael and De Kruijf, Marc and Adriaens, Jacob and Alfeld, Christopher and Bauer, Sean and Contavalli, Carlo and Dalton, Michael and Dukkipati, Nandita and Evans, William C. and Gribble, Steve and Kidd, Nicholas and Kononov, Roman and Kumar, Gautam and Mauer, Carl and Musick, Emily and Olson, Lena and Rubow, Erik and Ryan, Michael and Springborn, Kevin and Turner, Paul and Valancius, Valas and Wang, Xi and Vahdat, Amin},
	month = oct,
	year = {2019},
	pages = {399--413},
}

@inproceedings{he_easynet_2021,
	title = {{EasyNet}: 100 {Gbps} {Network} for {HLS}},
	shorttitle = {{EasyNet}},
	url = {https://ieeexplore.ieee.org/document/9556439/},
	doi = {10.1109/FPL53798.2021.00040},
	urldate = {2025-04-05},
	booktitle = {2021 31st {International} {Conference} on {Field}-{Programmable} {Logic} and {Applications} ({FPL})},
	author = {He, Zhenhao and Korolija, Dario and Alonso, Gustavo},
	month = aug,
	year = {2021},
	note = {ISSN: 1946-1488},
	pages = {197--203},
}

@misc{the_linux_foundation_myth-busting_2020,
	title = {Myth-busting {DPDK} in 2020},
	url = {https://dl.nextgeninfra.io/downloads/AvidThink-Linux-Foundation-Myth-busting-DPDK-in-2020-Research-Brief-REV-B.pdf},
	urldate = {2026-10-14},
	author = {The Linux Foundation},
	year = {2020},
}

@inproceedings{mcvoy_lmbench_1996,
author = {McVoy, Larry and Staelin, Carl},
title = {lmbench: portable tools for performance analysis},
year = {1996},
publisher = {USENIX Association},
address = {USA},
booktitle = {Proceedings of the 1996 Annual Conference on USENIX Annual Technical Conference},
pages = {23},
numpages = {1},
location = {San Diego, CA},
series = {ATEC '96}
}

@inproceedings{leverich_reconciling_2014,
	address = {Amsterdam The Netherlands},
	title = {Reconciling high server utilization and sub-millisecond quality-of-service},
	isbn = {978-1-4503-2704-6},
	url = {https://dl.acm.org/doi/10.1145/2592798.2592821},
	doi = {10.1145/2592798.2592821},
	language = {en},
	urldate = {2026-11-09},
	booktitle = {Proceedings of the {Ninth} {European} {Conference} on {Computer} {Systems}},
	publisher = {ACM},
	author = {Leverich, Jacob and Kozyrakis, Christos},
	month = apr,
	year = {2014},
	pages = {1--14},
}

@article{atikoglu_workload_2012,
	title = {Workload analysis of a large-scale key-value store},
	volume = {40},
	issn = {0163-5999},
	url = {https://dl.acm.org/doi/10.1145/2318857.2254766},
	doi = {10.1145/2318857.2254766},
	number = {1},
	urldate = {2026-11-09},
	journal = {ACM SIGMETRICS Performance Evaluation Review},
	author = {Atikoglu, Berk and Xu, Yuehai and Frachtenberg, Eitan and Jiang, Song and Paleczny, Mike},
	month = jun,
	year = {2012},
	pages = {53--64},
}

@inproceedings{belay_ix_2014,
	title = {{IX}: {A} {Protected} {Dataplane} {Operating} {System} for {High} {Throughput} and {Low} {Latency}},
	isbn = {978-1-931971-16-4},
	shorttitle = {{IX}},
	url = {https://www.usenix.org/conference/osdi14/technical-sessions/presentation/belay},
	language = {en},
	urldate = {2026-11-17},
	author = {Belay, Adam and Prekas, George and Klimovic, Ana and Grossman, Samuel and Kozyrakis, Christos and Bugnion, Edouard},
	year = {2014},
	pages = {49--65},
}

@inproceedings{ongaro_search_2014,
	title = {In {Search} of an {Understandable} {Consensus} {Algorithm}},
	isbn = {978-1-931971-10-2},
	url = {https://www.usenix.org/conference/atc14/technical-sessions/presentation/ongaro},
	language = {en},
	urldate = {2026-11-18},
	author = {Ongaro, Diego and Ousterhout, John},
	year = {2014},
	pages = {305--319},
}

@article{huang_tidb_2020,
	title = {{TiDB}: a {Raft}-based {HTAP} database},
	volume = {13},
	issn = {2150-8097},
	shorttitle = {{TiDB}},
	url = {https://dl.acm.org/doi/10.14778/3415478.3415535},
	doi = {10.14778/3415478.3415535},
	number = {12},
	urldate = {2026-11-18},
	journal = {Proceedings of the VLDB Endowment},
	author = {Huang, Dongxu and Liu, Qi and Cui, Qiu and Fang, Zhuhe and Ma, Xiaoyu and Xu, Fei and Shen, Li and Tang, Liu and Zhou, Yuxing and Huang, Menglong and Wei, Wan and Liu, Cong and Zhang, Jian and Li, Jianjun and Wu, Xuelian and Song, Lingyu and Sun, Ruoxi and Yu, Shuaipeng and Zhao, Lei and Cameron, Nicholas and Pei, Liquan and Tang, Xin},
	month = aug,
	year = {2020},
	pages = {3072--3084},
}

@phdthesis{ramdas_cckit_2023,
	type = {Doctoral {Thesis}},
	title = {{CCKit}: {FPGA} acceleration in symmetric coherent heterogeneous platforms},
	copyright = {http://rightsstatements.org/page/InC-NC/1.0/},
	shorttitle = {{CCKit}},
	url = {https://www.research-collection.ethz.ch/handle/20.500.11850/642567},
	doi = {10.3929/ethz-b-000642567},
	language = {en},
	urldate = {2024-10-22},
	school = {ETH Zurich},
	author = {Ramdas, Abishek},
	year = {2023},
	note = {Accepted: 2023-11-20T11:45:14Z},
}

@inproceedings{adya_cooperative_2002,
	title = {Cooperative {Task} {Management} without {Manual} {Stack} {Management}},
	url = {https://www.microsoft.com/en-us/research/publication/cooperative-task-management-without-manual-stack-management/},
	language = {en-US},
	urldate = {2026-11-26},
	author = {Adya, Atul and Howell, Jon and Theimer, Marvin and Bolosky, Bill and Douceur, John (JD)},
	month = jan,
	year = {2002},
}

@inproceedings{kalia_datacenter_2019,
	title = {Datacenter {RPCs} can be {General} and {Fast}},
	isbn = {978-1-931971-49-2},
	url = {https://www.usenix.org/conference/nsdi19/presentation/kalia},
	language = {en},
	urldate = {2026-11-26},
	booktitle = {{USENIX}},
	author = {Kalia, Anuj and Kaminsky, Michael and Andersen, David},
	year = {2019},
	pages = {1--16},
}

@misc{memcached,
  title = {Memcached - a Distributed Memory Object Caching System},
  author = {{Memcached contributors}},
  url = {https://memcached.org/about},
  urldate = {2025-04-14}
}

@misc{mft,
  title = {{{NVIDIA Firmware Tools (MFT)}}},
  author = {{NVIDIA Corporation}},
  year = 2026,
  url = {https://network.nvidia.com/products/adapter-software/firmware-tools/},
  urldate = {2026-12-01}
}

@inproceedings{qin_arachne_2018,
	title = {Arachne: {Core}-{Aware} {Thread} {Management}},
	isbn = {978-1-939133-08-3},
	shorttitle = {Arachne},
	url = {https://www.usenix.org/conference/osdi18/presentation/qin},
	language = {en},
	urldate = {2026-12-01},
	booktitle = {{USENIX}},
	author = {Qin, Henry and Li, Qian and Speiser, Jacqueline and Kraft, Peter and Ousterhout, John},
	year = {2018},
	pages = {145--160},
}

@article{peter_arrakis_2016,
	title = {Arrakis: {The} {Operating} {System} {Is} the {Control} {Plane}},
	volume = {33},
	issn = {0734-2071, 1557-7333},
	shorttitle = {Arrakis},
	url = {https://dl.acm.org/doi/10.1145/2812806},
	doi = {10.1145/2812806},
	language = {en},
	number = {4},
	urldate = {2026-12-04},
	journal = {ACM Transactions on Computer Systems},
	author = {Peter, Simon and Li, Jialin and Zhang, Irene and Ports, Dan R. K. and Woos, Doug and Krishnamurthy, Arvind and Anderson, Thomas and Roscoe, Timothy},
	month = jan,
	year = {2016},
	pages = {1--30},

}

@article{10.1145-37499.37504,
author = {Varghese, G. and Lauck, T.},
title = {Hashed and hierarchical timing wheels: data structures for the efficient implementation of a timer facility},
year = {1987},
issue_date = {Nov. 1987},
publisher = {Association for Computing Machinery},
address = {New York, NY, USA},
volume = {21},
number = {5},
issn = {0163-5980},
url = {https://doi.org/10.1145/37499.37504},
doi = {10.1145/37499.37504},
journal = {SIGOPS Oper. Syst. Rev.},
month = nov,
pages = {25–38},
numpages = {14}
}

@article{ramdas_cckit_2025,
author = {Ramdas, Abishek and Cock, David and Giardino, Michael and Korolija, Dario and Ruzhanskaia, Anastasiia and Schwyn, Daniel and Turowski, Adam and Alonso, Gustavo and Roscoe, Timothy},
title = {CCKit: An open-source toolkit for cache coherent accelerators},
year = {2025},
issue_date = {August 2025},
publisher = {Association for Computing Machinery},
address = {New York, NY, USA},
volume = {43},
number = {3},
issn = {0734-2071},
url = {https://doi.org/10.1145/3763790},
doi = {10.1145/3763790},
journal = {ACM Trans. Comput. Syst.},
month = sep,
articleno = {9},
numpages = {30}
}

@misc{vexiiriscv,
  title = {{VexiiRiscv}: like {VexRiscv}, but harder, better, faster, stronger},
  author = {{SpinalHDL}},
  url = {https://github.com/SpinalHDL/VexiiRiscv},
  urldate = {2026-12-08}
}

@inproceedings{lin_ringleader_2023,
	title = {{RingLeader}: {Efficiently} {Offloading} {Intra}-{Server} {Orchestration} to {NICs}},
	isbn = {978-1-939133-33-5},
	shorttitle = {{RingLeader}},
	url = {https://www.usenix.org/conference/nsdi23/presentation/lin},
	language = {en},
	urldate = {2026-12-04},
	booktitle = {{USENIX}},
	author = {Lin, Jiaxin and Cardoza, Adney and Khan, Tarannum and Ro, Yeonju and Stephens, Brent E. and Wassel, Hassan and Akella, Aditya},
	year = {2023},
	pages = {1293--1308},
}

@misc{nvidia_corporation_nvidia_2021,
	title = {{NVIDIA} {BlueField}-2 {DPU} - {Data} {Center} {Infrastructure} on a {Chip}},
	url = {https://www.nvidia.com/content/dam/en-zz/Solutions/Data-Center/documents/datasheet-nvidia-bluefield-2-dpu.pdf},
	urldate = {2023-08-14},
	author = {NVIDIA Corporation},
	year = {2021},
}

@article{amazon_web_services_security_2026,
	title = {The {Security} {Design} of the {AWS} {Nitro} {System} - {AWS} {Whitepaper}},
	language = {en},
	author = {Amazon Web Services},
	year = {2026},
}

@misc{intel_corporation_improving_2007,
	title = {Improving {Network} {Performance} in {Multi}-{Core} {Systems}},
	url = {https://www.intel.com/content/dam/support/us/en/documents/network/sb/318483001us2.pdf},
	urldate = {2026-12-08},
	author = {Intel Corporation},
	year = {2007},
}

@misc{chauhan_navigating_2023,
	title = {Navigating {Cache} {Coherence}: {The} {Back}-{Invalidate} {Feature} in {CXL} 3.0 - {Verification} - {Cadence} {Blogs} - {Cadence} {Community}},
	shorttitle = {Navigating {Cache} {Coherence}},
	url = {https://community.cadence.com/cadence_blogs_8/b/fv/posts/navigating-cache-coherence-the-back-invalidate-feature-in-cxl-3-0},
	language = {en},
	urldate = {2026-12-08},
	author = {Chauhan, Rajneesh},
	month = nov,
	year = {2023},
}

@inproceedings{hu_sbb_2026,
	title = {{SBB}: {Eliminating} {Centralized} {Bottlenecks} in {Userspace} {Network} {Runtime}},
	isbn = {978-1-939133-55-7},
	shorttitle = {{SBB}},
	url = {https://www.usenix.org/conference/osdi26/presentation/hu-kang},
	language = {en},
	urldate = {2026-12-08},
	booktitle = {{USENIX}},
	author = {Hu, Kang and Dong, Shuqi and Li, Chuandong and Yi, Ran and Zhang, Zonghao and Yao, Yiming and An, Bo and Zhang, Jie and Wang, Xiaolin and Luo, Yingwei and Wang, Zhenlin and Zhou, Diyu},
	year = {2026},
	pages = {473--489},
}

\end{document}